\documentclass[iicol,pdflatex,sn-basic]{sn-jnl}
\newtheorem{lemma}{Lemma}

\usepackage{graphicx}%
\usepackage{multirow}%
\usepackage{amsmath,amssymb,amsfonts}%
\usepackage{amsthm}%
\usepackage{mathrsfs}%
\usepackage[title]{appendix}%
\usepackage{xcolor}%
\usepackage{textcomp}%
\usepackage{manyfoot}%
\usepackage{booktabs}%
\usepackage{algorithm}%
\usepackage{algorithmicx}%
\usepackage{algpseudocode}%
\usepackage{listings}%
\usepackage{tikz}
\usetikzlibrary{shapes.geometric,arrows.meta,positioning}

\AtBeginDocument{%
}

\newcommand{\rhov}{\boldsymbol{\rho}}
\newcommand{\rhot}{\tilde{\boldsymbol{\rho}}}   
\newcommand{\rhob}{\bar{\boldsymbol{\rho}}}     
\providecommand{\todo}[1]{\textcolor{red}{[TODO: #1]}}

\theoremstyle{thmstyleone}%
\newtheorem{theorem}{Theorem}
\newtheorem{proposition}[theorem]{Proposition}%

\theoremstyle{thmstyletwo}%

\theoremstyle{thmstylethree}%

\newcommand{\shorttitle}{Topology optimization with design-dependent contact}
\newcommand{\shortauthors}{RI Ciobotia, C Kassapoglou, SGP Castro}
\makeatletter
\def\ps@headings{%
  \def\@oddhead{\headerfont\hfill\itshape\shorttitle\hfill}%
  \let\@evenhead\@oddhead
  \def\@oddfoot{\rlap{\footerfont\shortauthors}\hfill\hspace*{2cm}{\footerfont Preprint}\hfill\llap{\footerfont\thepage}}%
  \let\@evenfoot\@oddfoot
  \let\@mkboth\@gobbletwo}
\makeatother

\begin{document}

\title{Topology optimization with design-dependent contact surfaces}

\author*[1]{\fnm{Raluca-Ioana} \sur{Ciobotia}}\email{R.I.Ciobotia@tudelft.nl} 

\author[1]{\fnm{Christos} \sur{Kassapoglou}}\email{C.Kassapoglou@tudelft.nl}  

\author*[1]{\fnm{Saullo G.P.} \sur{Castro}}\email{S.G.P.Castro@tudelft.nl}  

\affil*[1]{\orgdiv{Department of Aerospace Structures and Materials}, \orgname{Delft University of Technology}, \orgaddress{Kluyverweg 1, \postcode{2629HS} \city{Delft}, \country{The Netherlands}}}

\abstract{
In topology optimization with unilateral contact, the potential contact surface is usually prescribed a priori, although its location may be a consequence of the design. Existing density-based formulations either keep the interface fixed or change it by deleting low-density elements, which makes the sensitivities discontinuous or leaves the deletion out of the sensitivity analysis. The present study introduces a nodal contact participation factor, computed from the element densities around each candidate contact node, that scales the contact constraint of the node continuously between fully active and absent, such that the interface becomes a differentiable function of the design on a fixed mesh. A node leaves the interface by an algebraic retraction of its gap and, in the limit of vanishing participation, transmits no force and adds no stiffness while its design derivative stays finite and non-zero.  The contact state is solved on the central path of an interior-point relaxation, which reduces the adjoint analysis to one back-substitution per response. The method is demonstrated on a pin-loaded lug in frictionless small-sliding contact with a rigid wall, with and without a minimum clearance constraint and starting from two initial designs. The unconstrained lug rests on the wall, which carries about 85\% of the vertical pin load even when starting without material near it. A 10~mm clearance constraint removes all material from the wall region and raises the compliance by 346\%. Material is shown to move towards and also retract from the opposing rigid body.
}

\keywords{Topology optimization, Unilateral contact, Design-dependent contact interface, Interior-point relaxation, Adjoint sensitivities, Clearance constraint}

\maketitle
\thispagestyle{empty}

\section{Introduction}\label{sec:intro}

In components that transmit load through unilateral contact, such as a pin-loaded lug, the bearing region follows from the hole and the material around it, and is therefore a function of the design. Even for a pin in a fixed hole with an initial clearance, the arc of contact grows with the load \citep{ciavarella_state_2001}, and the contact geometry together with the outer shape of the lug governs the stress concentration \citep{pedersen_stress_2019}. In topology optimization, however, the potential contact interface is usually prescribed a priori as a fixed set of boundary nodes or surfaces whose location does not change with the density field \citep{fancello_topology_2006,luo_topology_2016,schmidt_robust_2024,wang_499-line_2025,rinderer_topology_2026}. This is also the case for the pin-loaded lugs optimized by \citet{stromberg_topology_2010} and \citet{schmidt_robust_2024,schmidt_topology_2026}, where the contact nodes are fixed on the hole. Lugs are fatigue-critical joints of aircraft structures \citep[Section~18.2]{schijve_fatigue_2009}, and a clearance may be required between the lug and another part under normal loads, such that this part is engaged by contact as a secondary load path only under ultimate loads. Such a secondary load path relates to the fail-safe principle, which in topology optimization has been formulated as the requirement that the structure remains operable after local damage \citep{jansen_topology_2014,zhou_fail-safe_2016}.

Material added or removed at the interface moves the contact surface that might meet the opposing body. This changes any functional defined over it, such as the transmitted load, the clearance under load or the distribution of contact pressure. The set of entities that carry contact conditions is a function of the design variables, therefore any sensitivity of a response defined on the contact surface should be evaluated with respect to the placement of the material.

\subsection{Contact in topology optimization}\label{sec:intro-contact}

Frictionless unilateral interactions between two bodies in contact mechanics are described by the Signorini conditions, namely a non-negative gap $g$ between the bodies, a non-negative contact force magnitude $f$, and the complementarity between them, $fg=0$ \citep[Section~5.1]{wriggers_computational_2006}.

The treatment of these conditions determines what non-smoothness the optimizer inherits. A penalty method, as \citet{niu_topology_2019} do for frictionless node-to-node contact in their topology optimization study with a constraint on contact pressure uniformity, admits penetration and has a non-smooth point at zero gap, where the contact stiffness jumps from zero to the penalty value. The penetration disappears only as the penalty goes to infinity, but the system becomes ill-conditioned, therefore there is a trade-off between accuracy and conditioning \citep[Section~6.3]{wriggers_computational_2006}. Lagrange multipliers enforce the condition exactly but need an active set, as in \citet{lawry_level_2015} in their level-set extended finite element method (XFEM) topology optimization study, so the problem is smooth only for a fixed contact status and has a non-differentiable point wherever the status changes. \citet{kristiansen_topology_2020} also use Lagrange multipliers, in another study with a contact pressure distribution constraint, writing the complementarity conditions as non-smooth equations that are solved together with equilibrium by Newton's method. The augmented Lagrangian is a combination of the two, carrying a multiplier in addition to a penalty term, and reaches exact impenetrability at a finite penalty parameter, either through multiplier updates \citep{simo_augmented_1992} or by solving for the multipliers with a generalized Newton method \citep{alart_mixed_1991}. However, the tangent is still discontinuous where the multiplier equals the penalty times the gap \citep{stupkiewicz_sensitivity_2010}. Adjoint sensitivities have been derived for all three enforcements in mortar-based contact topology optimization \citep{rinderer_topology_2026}, but they are taken at the contact status of the converged state. On the other hand, smoothed complementarity functions \citep{kanzow_noninterior_1996}, derived from non-smooth ones such as that of \citet{fischer_special_1992}, and barrier methods \citep[Section~6.3.7]{wriggers_computational_2006} remove the switch between contact and separation, and with it the non-smoothness, at the price of a strictly feasible starting point and possible ill-conditioning. \citet{kloosterman_geometrical-based_2001}, for example, combine a shifted logarithmic barrier with an augmentation for finite element contact, and \citet{zong_topology_2022} use a compactly supported barrier to model contact in their topology optimization study with frictional external and self-contact. Earlier contact topology optimization studies dealt with the non-smoothness in other ways: \citet{klarbring_truss_1995} formulated truss design with unilateral contact as a linear program, \citet{petersson_topology_1997} reformulated the design of sheets in contact as a non-differentiable convex problem solved by a subgradient method, and \citet{mankame_topology_2004} and \citet{luo_topology_2016} regularized the contact law.

Whether non-smoothness matters at all depends on how the optimization problem is solved. Density-based parametrizations carry one variable per element, therefore the number of design variables can easily reach $10^4-10^5$ on a moderate two-dimensional mesh and even $10^6$ or more for a three-dimensional problem \citep{sigmund_usefulness_2011}. At that scale gradient-free alternatives remain prohibitive \citep{sigmund_usefulness_2011}, as also concluded by \citet{kus_gradient-free_2025} in their gradient-free neural topology optimization method applied to a toughness optimization of a structure undergoing brittle fracture, where it was acknowledged that gradient-based topology optimization is still more efficient for problems that are differentiable. Therefore first-order methods remain the more affordable option, provided they are combined with an adjoint method, whose cost is independent of the number of design variables and grows instead with the number of responses \citep{tortorelli_design_1994}, as also put forward by \citet{martins_enabling_2021} even for costly high-fidelity models with up to hundreds of millions of design variables. For this reason the method of moving asymptotes (MMA) \citep{svanberg_method_1987} and its globally convergent variant, GCMMA \citep{svanberg_class_2002}, are the standard choice \citep{bendsoe_topology_2003}, but they assume the response is differentiable. A formulation which is only piecewise smooth, or where the contact surface appears and disappears by a threshold, may fail where the optimizer is deciding whether a surface should exist at all, and what needs to be smoothed is not only the contact law but also the map from the design variables to the entities describing the contact surface.

\subsection{Sensitivity analysis for unilateral contact}\label{sec:intro-sensitivity}

A density-based contact formulation for topology optimization must differentiate through two transitions: a node changing its contact status, and the contact interface changing through solid-void shifts of its elements. Across a change of contact status the sensitivities are in general discontinuous, and the response is differentiable only almost everywhere \citep{stupkiewicz_sensitivity_2010}.

The first obstruction rests on a three-way partition of the contact boundary: a point may be strictly active (zero gap, positive force), strictly inactive (zero force, positive gap) and biactive (zero gap, zero force; in contact but carrying no force). The derivative problem carries nothing on the strictly inactive part, where the force derivative vanishes and the gap one is unconstrained, equalities on the strictly active part, and inequalities on the biactive part, as shown in \autoref{eq:biactive-partition}. This is the pointwise form of the conical derivative of the solution map of the Signorini problem \citep[Section~6]{mignot_controle_1976}; see also \citet[Chapter~4]{sokolowski_introduction_1992}.

\begin{flalign}\label{eq:biactive-partition}
&\begin{aligned}
&g_i \ge 0,\; f_i \ge 0,\; f_i g_i = 0, \\[3pt]
&\begin{cases}
f_i' = 0, & i \in \mathcal{I},\\[2pt]
g_i' = 0, & i \in \mathcal{A},\\[2pt]
g_i' \ge 0,\; f_i' \ge 0,\; g_i' f_i' = 0, & i \in \mathcal{B}, \; \text{where}
\end{cases} \\[4pt]
&\begin{aligned}[t]
  \mathcal{I} &= \{\, i : g_i > 0 \,\}, \quad \mathcal{A} = \{\, i : f_i > 0 \,\},\\
  \mathcal{B} &= \{\, i : g_i = f_i = 0 \,\}
\end{aligned}
\end{aligned}&
\end{flalign}

One tradition is to avoid the biactive question by changing the formulation. \citet{kanno_exploiting_2020} tackled the stiffness maximization of trusses and continua with frictionless contact, but reformulated it such that the complementarity constraints disappear. The compliance of a design is defined as a supremum over the admissible displacements subject to non-penetration constraints, i.e., a non-negative gap. The Lagrange dual of this supremum makes the Lagrange multipliers of these constraints, which are the contact forces, ordinary variables restricted to one sign, and standard solvers can then be applied. The contact conditions are still satisfied exactly, and a biactive node, where a multiplier and its gap vanish together, is an admissible state of this formulation and no separate treatment is needed. However, it does not accommodate other types of objectives such as displacements or contact forces because they are functions of the equilibrium state but not optimal values of the contact problem, therefore the dual formulation is not available. A different way of changing the formulation is to smooth it. \citet{hilding_heuristic_2000} proposes a smoothing procedure for structures under unilateral constraints, replacing the complementarity condition in \autoref{eq:biactive-partition} by $\phi_\mu(f, g) = f + g - \sqrt{(f-g)^2 + 4\mu ^2}, \; \mu > 0$, the function of \citet{facchinei_smoothing_1999}, and solving a sequence of smoothed problems for decreasing $\mu$ whose gradients exist everywhere, converging to the solutions of the original problem. The zero set of $\phi_\mu$, namely $f>0$, $g>0$, $fg=\mu^2$, is that of the smoothing function of \citet{kanzow_noninterior_1996} with $\mu$ replaced by $\mu^2$, so the smoothed state coincides with the central path of an interior-point relaxation of the contact conditions.

A second tradition confronts the biactive set. \citet{hilding_minimization_1999} studied the design of structures minimizing the maximum force resulting from unilateral contact, posing it as a mathematical program with complementarity constraints. The optimization was solved with two methods adapted from the mathematical programming literature, and also with MMA, substituting directional derivatives for gradients where the objective was not differentiable.  Their numerical examples concern trusses and elastic ropes in contact with rigid obstacles. The companion review \citep{hilding_optimization_1999} explains that in such problems the biactive set cannot be ignored in general, illustrating this with a three-bar example whose optimum sits right at such a point. It is also where the stationarity concepts for such programs part ways, since they coincide only under strict complementarity, i.e., without biactive indices \citep{scheel_mathematical_2000}.\citet{stromberg_topology_2010} pair unilateral contact with SIMP (Solid Isotropic Material with Penalization) to minimize compliance in two and three dimensions using adjoint sensitivities. They note that any reformulation of the Signorini conditions is either non-smooth or has a singular Jacobian at the intermediate contact state, such that standard Newton theory does not apply, although the method may still work in practice when such points are isolated. They treat contact with both the smoothing of \citet{facchinei_smoothing_1999} and with an exact, non-smooth augmented Lagrangian formulation, finding the latter slightly more efficient, handling non-smooth points again by picking one possible directional derivative.

\subsection{Design-dependent contact surfaces in density-based topology optimization}

The second obstruction concerns the contact interface changing through solid-void transitions of its elements. In a level set parametrization, the boundary is represented sharply by the zero iso-contour of a scalar field \citep{vandijk_level-set_2013}. \citet{chaudetdumas_shape_2023} optimized the whole boundary of a three-dimensional elastic body in frictional contact with a curved obstacle, including the contact zone, therefore normals and gaps are available at each iteration and contact can be imposed on them exactly. When level set methods are driven by the shape derivative alone, holes can merge or vanish but cannot nucleate in two dimensions, so the result depends on the initial design \citep{allaire_structural_2004}. Topological derivatives \citep{sokolowski_topological_1999} are commonly added for this purpose \citep{vandijk_level-set_2013}, as done for contact with a rigid foundation and given friction by \citet{myslinski_level_2008}. \citet{lawry_level_2015} imposed frictionless contact between two material phases with an explicit level set method and an XFEM discretization, later extended to finite strains and large sliding \citep{lawry_level_2018}.

As for density parametrizations, SIMP spreads material over a fixed mesh and nucleates freely \citep{bendsoe_optimal_1989}, but the surface is not represented explicitly. It is implied by where the density changes, and since the transition between solid and void is smeared over several elements, its location is not well defined. The surface can be recovered by thresholding the densities, disregarding its sensitivity \citep{zhang_new_2008}, or from the gradient of a smoothed density field \citep{clausen_topology_2015}, but this inference of the surface from the density is what resists differentiation. \citet{stromberg_topology_2010} had a fixed set of potential contact nodes. \citet{niu_topology_2019} keep all potential node-to-node pairs in the contact analysis, where void elements are weak material, and use a density threshold on the adjacent elements only to exclude void pairs from the evaluation of the contact-pressure variance. \citet{niu_topology_2020} apply the same threshold to switch off friction on void pairs, which remain in the normal contact formulation. \citet{kristiansen_topology_2020} minimized a $p$-norm of the contact pressure over an a priori unknown contact area with a predefined potential contact boundary, using a Lagrange multiplier contact formulation with and without friction, and the contact area for each element is scaled with the Heaviside projection of its density to exclude void elements from contact pressure computations. They note that, in theory, all interior nodes can be used as potential contact nodes, which would increase the degrees of freedom, and raise the question of how to strictly define the area attached to each contact node, especially in a staircase-like region. \citet{schmidt_topology_2026} show that such discretization errors at curved contact surfaces mislead stress-constrained contact topology optimization, and restore the exact geometry of a predefined contact surface with blending functions. Another concern is the possibility of having more grey material near the interface because of its higher compliance, distributing contact forces more uniformly. Void nodes on predefined contact boundaries are handled in other ways as well. \citet{wang_499-line_2025} exclude the nodes surrounded by low-density elements from the convergence check of the Newton iterations, and note that the potential contact positions must be defined before the analysis. \citet{liu_density-driven_2026} scale the penalty contact virtual work by a power of the smaller of the densities on the two sides of a contact pair, such that contact vanishes continuously in void regions, but contact may still occur only on predefined potential contact boundaries. \citet{zhang_topology_2022} constrain the maximum contact pressure through a KS aggregate, again over prescribed contact regions.

Some methods let the design itself decide where contact happens. \citet{kumar_computational_2019,kumar_topology_2021} optimize compliant mechanisms by laying circular cut-outs over a hexagonal mesh. The cut-outs remove material and also create rigid obstacles, and the code works out which surfaces touch (the mechanism with itself or with an obstacle) while it analyses each candidate. Their goal is to match a target curve, either the path of an output point or the shape of a chosen member, so contact is a tool for reaching that curve and is not optimized. Because the candidate changes shape at every step, they have no gradients and use a random search instead. A related difficulty arises for design-dependent pressure loads, which act on a surface that moves with the material. \citet{hammer_topology_2000} apply the pressure on iso-density curves fitted between end points chosen a priori, and note that the load is not differentiable where such a curve coincides with an element boundary, whereas \citet{chen_topology_2001} replace the pressure by a fictitious thermal load and \citet{sigmund_topology_2007} by a mixed displacement-pressure formulation, both without constructing the surface explicitly. In another study not related to contact but to topology optimization with boundary-dependent loads, \citet{kumar_topology_2020,kumar_topology_langelaar_2021} solve one extra smooth equation, Darcy flow with a drainage term, whose pressure depends on the density, convert it into nodal forces, and obtain gradients with the adjoint method. 

\citet{zong_topology_2022} combine SIMP with the barrier-based Incremental Potential Contact (IPC) model of \citet{li_ipc_2020}, extending the narrow-band procedure of \citet{bruns_tortorelli_2003} to obtain the contact surfaces. A depth-first search from the cells carrying boundary conditions identifies the connected components whose cells exceed a density threshold $\eta$, and the boundaries of the surviving components form the contact surface. The adjoint is then taken of the system that survives this removal. The removal process is not differentiated, which is consistent with \citet{bruns_tortorelli_2003}, who exclude removed degrees of freedom from the sensitivity analysis and note that the resulting sensitivities are discontinuous. The interface then moves because the density and sensitivity filters spread material into neighbouring void cells. Outside topology optimization, the IPC barrier has been differentiated with an adjoint method for shape design \citep{huang_differentiable_2024}.

Third-medium methods fill the void with a very soft material that stiffens when compressed, so contact appears wherever two parts press together. The approach was introduced by \citet{wriggers_finite_2013} with a threshold-based activation of the contact stiffness, whereas the regularized formulations of \citet{bluhm_internal_2021} and \citet{frederiksen_topology_2024} are used in density-based design at large strains, which can also involve self-contact. Third-medium contact has since been used to design metamaterials \citep{dalklint_computational_2023} and thermo-mechanical regulators \citep{dalklint_topology_2025}, extended to three dimensions \citep{frederiksen_improved_2025}, and made available as a compact implementation \citep{frederiksen_matlab_2026}. These methods need no list of contact surfaces, and they avoid the definition of a surface or a gap by design, therefore in their regularized form the formulation is fully differentiable. A material point method has likewise been used to handle contact between surfaces generated during the design without identifying them, albeit with sticky contact \citep{hassan_contact-aware_2026}.

\subsection{Contributions and outline}

The present study addresses both obstructions together. The change of the interface is handled by keeping the contact surface explicit, as opposed to third-medium methods, which avoid defining the interface and therefore do not provide design responses such as the clearance between the designable region and a contacting body as a differentiable function of the design; in these methods the apparent contact boundary depends on the density threshold chosen \citep{frederiksen_improved_2025}. A nodal contact participation factor, referred to as the switch from now on, is attached to every candidate contact node and acts as a continuous switch between fully active and absent from the contact surface, which makes the interface a differentiable function of the density field on a fixed mesh (\autoref{sec:switch}). Unlike the density-driven contact model of \citet{liu_density-driven_2026}, which scales the contact contribution on predefined boundaries by the density itself, the switch is driven by the density jump across the faces around a candidate node, such that candidates inside the solid do not participate, and a node that leaves the interface also has its gap retracted. The change of contact status is removed by solving the contact conditions on the central path of an interior-point relaxation (\autoref{sec:contact}). This relaxed state coincides with the smoothed state of \citet{hilding_heuristic_2000} and \citet{stromberg_topology_2010}, and interior-point solvers for contact exist \citep{christensen_formulation_1998,miyamura_combined_2010}. The contribution lies instead in keeping the barrier parameter finite, such that the state is smooth with respect to the design, and in an adjoint analysis that reuses the factorized barrier tangent. In the case study, a pin-loaded lug as in \citet{stromberg_topology_2010} and \citet{schmidt_robust_2024,schmidt_topology_2026}, the interface with an opposing wall is a function of the design, and a clearance to this wall is constrained.

The adopted regime is that of small-sliding frictionless unilateral contact under small displacements. It is acknowledged that finite sliding and frictional contact further complicate the formulation of the problem. Friction adds a tangential complementarity condition which is history dependent under Coulomb's law, therefore the design sensitivity becomes a quantity accumulated over the load history rather than a property of just the final state \citep{michaleris_tangent_1994,stupkiewicz_sensitivity_2010}, as also stated by \citet{niu_topology_2020} and \citet{zong_topology_2022}. Finite sliding makes the contact pairing and the gap-to-displacement law depend on the deformation of the opposing body \citep[Chapter~9]{wriggers_computational_2006}. In the small-sliding case no contact search is needed and the contact kinematic transformation matrix can be assembled once and held fixed \citep[Chapter~8]{wriggers_computational_2006}, and without friction the state depends only on the final load, which isolates the design dependence of the contact surface from that of the contact kinematics.

The remainder of the paper is organized as follows. \autoref{sec:methods} develops the proposed formulation: the density parametrization, the switch, the contact problem, the optimization problem and the adjoint sensitivities. \autoref{sec:results} applies the method to a pin-loaded lug with a clearance constraint, and \autoref{sec:conclusion} summarizes the findings and outlines future work.

\section{Methods}\label{sec:methods}

\autoref{sec:parametrization} defines the design parametrization as a function of the density field, \autoref{sec:switch} assembles the nodal participation factor which \autoref{sec:contact} uses to scale the contact constraints in the contact formulation. \autoref{sec:optimization} gives the formulation of the optimization problem along with the design update strategy, and \autoref{sec:sensitivity} differentiates the resulting state with respect to the design.

\subsection{Design parametrization}\label{sec:parametrization}

The design domain is discretized into $N_e$ finite elements carrying design variables $\rhov \in [0,1]^{N_e}$. An element $e$ has centroid $\mathbf{x}_e$ and volume $V_e$. A three-field parametrization maps the design variables to so-called physical densities through two successive operations. Firstly, the density filter of \citet{bruns_topology_2001} replaces the density of each element by a weighted average of the design variables of the elements whose centroids lie within a radius $r$ (\autoref{eq:filter}). The weight $w_{le}$ of element $l$ in the average for element $e$ decays linearly with the centroid distance $\lVert\mathbf{x}_l-\mathbf{x}_e\rVert$ and vanishes beyond $r$, and the filter matrix $\mathbf{W}$ collects these weights and normalizes them. The filter makes the problem well posed \citep{bourdin_filters_2001}, and the filtered densities $\rhot$ prevent checkerboard patterns \citep{diaz_checkerboard_1995} and mesh dependence \citep{sigmund_numerical_1998}.

\begin{equation}\label{eq:filter}
\begin{aligned}
\rhot &= \mathbf{W}\rhov, \; \text{where} \quad W_{le} = \frac{w_{le}V_e}{\sum_{k=1}^{N_e} w_{lk}V_k}, \\
w_{le} &= \max \left\{ 0,\, 1-\frac{\lVert\mathbf{x}_l-\mathbf{x}_e\rVert}{r} \right\}
\end{aligned}
\end{equation}

Secondly, the smoothed Heaviside projection of \citet{wang_projection_2011} (\autoref{eq:heaviside}), which generalizes that of \citet{guest_achieving_2004} to an arbitrary threshold, pushes the filtered densities $\rhot$ towards 0 or 1, with $\eta \in (0,1)$ the threshold and $\beta$ the sharpness, satisfying $H_\beta(0)=0$ and $H_\beta(1)=1$, and recovering the identity as $\beta \to 0$ and a step at $\eta$ as $\beta \to \infty$. Only the resulting physical densities $\rhob$ enter the material interpolation and the participation factor, while the optimizer updates $\rhov$ alone. The steepness is usually raised gradually by a continuation approach in order to first explore a smooth, nearly convex problem and have less chance to converge to a poor local minimum \citep{sigmund_numerical_1998,sigmund_topology_2013}.

\begin{equation}\label{eq:heaviside}
\begin{split}
\bar{\rho}_e &= H_\beta(\tilde{\rho}_e) \\
&= \frac{\tanh(\beta\eta)+\tanh\bigl(\beta(\tilde{\rho}_e-\eta)\bigr)}
        {\tanh(\beta\eta)+\tanh\bigl(\beta(1-\eta)\bigr)},
\quad e \in \overline{1,N_e}
\end{split}
\end{equation}

The stiffness of element $e$ follows the modified SIMP interpolation \citep{sigmund_morphology-based_2007} of the power law of \citet{bendsoe_optimal_1989} in \autoref{eq:simp}, in which a small void stiffness $E_{\mathrm{void}}>0$ avoids a singular stiffness matrix:

\begin{equation}\label{eq:simp}
\mathbf{K}_e = \bigl[E_{\mathrm{void}} + \bar{\rho}_e^{\,p}\,(E_{\mathrm{solid}} - E_{\mathrm{void}})\bigr]\mathbf{K}_{e0}
\end{equation}
where $p$ is the penalty and $\mathbf{K}_{e0}$ is the element stiffness matrix for a unit Young's modulus.

\subsection{Nodal participation factor}\label{sec:switch}

A switch mechanism maps the density field onto the contact candidate nodes, followed by a retraction that governs how the node leaves the interface. Starting from the physical densities $\rhob \in [0,1]^{N_e}$ in the three-field parametrization, to identify which faces of the mesh lie on a material interface, the face-wise indicator of \citet{mousavi_extending_2023} is used, which maps the jump of the density across a face to a boundary indicator in order to impose interface conditions in viscothermal acoustics. Face-wise density jumps were used earlier to place design-dependent convective boundaries without tracking the interface \citep{bruns_topology_2007,zhou_industrial_2016}, while \citet{clausen_topology_2015} detect interfaces from the gradient of a smoothed density field.

Let $\mathcal{F}_{\mathrm{int}}$ be the set of faces shared by two elements $e_1,e_2$, and $\mathcal{F}_{\mathrm{ext}}$ the set of faces on the exterior of the design domain, which have a single adjacent element $e_1$ and a void exterior. The indicator of a face $f$ is the squared jump of the element densities across it:
\begin{equation}\label{eq:face-indicator}
\gamma_f =
\begin{cases}
\bigl(\bar{\rho}_{e_1}-\bar{\rho}_{e_2}\bigr)^{2} &, f\in\mathcal{F}_{\mathrm{int}}\\[3pt]
\bar{\rho}_{e_1}^{\,2} &, f\in\mathcal{F}_{\mathrm{ext}}
\end{cases}
\end{equation}

It vanishes inside uniform solid or void regions and equals one across a sharp solid-void interface, so it detects a change of material state. The square makes $\gamma_f$ non-negative and stationary at $\bar{\rho}_{e_1}=\bar{\rho}_{e_2}$, where the absolute value of the jump used by \citet{bruns_topology_2007} is not differentiable, and the derivatives are
\begin{equation}\label{eq:face-indicator-grad}
\begin{split}
\frac{\partial \gamma_f}{\partial \bar{\rho}_{e_1}} = -\frac{\partial \gamma_f}{\partial \bar{\rho}_{e_2}} = 2\bigl(\bar{\rho}_{e_1}-\bar{\rho}_{e_2}\bigr) &, \quad f\in\mathcal{F}_{\mathrm{int}} \\
\frac{\partial \gamma_f}{\partial \bar{\rho}_{e_1}} = 2\bar{\rho}_{e_1} &, \quad f\in\mathcal{F}_{\mathrm{ext}}
\end{split}
\end{equation}

Where more participation is wanted, the solid side is made more solid and the void side more void, and where less is needed the two densities are blurred towards each other until the face deactivates. By the chain rule, $\partial \gamma_f/\partial\boldsymbol{\rho}$ contains the factor $H'_{\beta}(\tilde{\rho}_e)$, so the optimizer receives a signal only where the density is in the transition band of the projection; a steeper $\beta$ gives a crisper interface but narrows that band.

Since $\gamma_f$ detects contrast, it cannot distinguish an interface from an oscillation: on a checkerboard every interior face reaches $\gamma_f=1$. The density filter attenuates such patterns but does not remove them, and a sharp projection can restore them in $\bar{\boldsymbol{\rho}}$. This is another reason why $\beta$-continuation should be applied. \citet{clausen_topology_2015} avoid the problem by detecting interfaces on a field that is smoothed a second time.

A candidate node $i$ participates in the interface to the degree that any of its incident faces does, so the nodal switch $s_i$ is a smooth maximum of the face indicators over the set $\mathcal{F}_i$ of faces incident on the node. Five conditions should be met: 

\begin{enumerate}
    \item $s_i\in[0,1]$; 
    \item $s_i=0$ if all incident faces are inactive and $s_i\le\max_{f\in\mathcal{F}_i}\gamma_f$, such that a node in a diffuse region cannot be more active than its most active face; 
    \item  $s_i=1$ as soon as one incident face is fully active; 
    \item monotonicity, $\partial s_i/\partial\gamma_f\ge 0$; 
    \item  $C^1$ smoothness with $s_i\to\max_f\gamma_f$ as the aggregation parameter $P$ grows.
\end{enumerate}

The KS function of \citet{kreisselmeier_application_1983} aggregates the face indicators of node $i$ as:

\begin{equation}\label{eq:ks}
\begin{split}
&\mathrm{KS}_i=\frac{1}{P}\ln\sum_{f\in\mathcal{F}_i}e^{P\gamma_f}, \\
&\max_{f}\gamma_f\;\le\;\mathrm{KS}_i\;\le\;\max_{f}\gamma_f+\frac{\ln|\mathcal{F}_i|}{P}
\end{split}
\end{equation}

It exceeds one as soon as faces are active (e.g., it equals 1.14 with four out of eight faces active, $|\mathcal{F}_i|=8$, $P=10$). Its mean-normalized form,
\begin{equation}\label{eq:ks-normalized}
\overline{\mathrm{KS}}_i=\mathrm{KS}_i-\frac{\ln|\mathcal{F}_i|}{P}=\frac{1}{P}\ln\Bigl(\frac{1}{|\mathcal{F}_i|}\sum_{f\in\mathcal{F}_i}e^{P\gamma_f}\Bigr)
\end{equation}
is bounded by the maximum and vanishes in bulk, but with $m$ fully active faces it falls short of one by $(1/P)\ln(|\mathcal{F}_i|/m)$.

The power mean $\bigl(|\mathcal{F}_i|^{-1}\sum_f\gamma_f^{P}\bigr)^{1/P}$ has the same weakness: with $m$ fully active faces it equals $(m/|\mathcal{F}_i|)^{1/P}$, which is below one (0.93 with four of eight faces and $P=10$). The probabilistic sum $1-\prod_{f}(1-\gamma_f)$ inflates beyond the largest face indicator, reaching 0.94 on a node with four faces at $\gamma_f=0.5$. Violations of (i)-(iii) enter the state problem, whereas a wrong-signed gradient only misdirects a step of a globally convergent optimizer \citep{svanberg_class_2002}, so monotonicity alone is given up and the induced exponential aggregate of \citet{kennedy_improved_2015} is adopted:
\begin{equation}\label{eq:switch}
\begin{split}
&s_i = \frac{\sum_{f\in\mathcal{F}_i}\gamma_f\,e^{P\gamma_f}}{\sum_{j\in\mathcal{F}_i}e^{P\gamma_j}}
= \sum_{f\in\mathcal{F}_i}\omega_f\,\gamma_f, \\
&\omega_f=\frac{e^{P\gamma_f}}{\sum_{j\in\mathcal{F}_i}e^{P\gamma_j}}
\end{split}
\end{equation}

$s_i$ is a convex combination of the face indicators of the node in which the faces with the largest $\gamma_f$ dominate more strongly as $P$ grows. Its gradient,
\begin{equation}\label{eq:switch-grad}
\frac{\partial s_i}{\partial\gamma_f}=\omega_f\bigl(1+P(\gamma_f-s_i)\bigr)
\end{equation}
is negative for $\gamma_f<s_i-1/P$, so sharpening a weak face can in principle reduce the participation of its node. The error with respect to the true maximum is bounded by
\begin{equation}\label{eq:switch-defect}
\max_{f\in\mathcal{F}_i}\gamma_f-\bigl(|\mathcal{F}_i|-1\bigr)e^{-P\Delta}
\;\le\; s_i \;\le\;
\max_{f\in\mathcal{F}_i}\gamma_f
\end{equation}
with $\Delta$ the gap between the largest face indicator of the node and the largest strictly smaller one. The error therefore decays exponentially in $P$ on crisp designs, where $\Delta=1$, and remains appreciable only in grey regions, where the interface is not yet decided. \autoref{app:switch-params} derives the choice of $P$. For a tolerance $\varepsilon$ on the error of a crisp design, where $\Delta=1$ in \autoref{eq:switch-defect}, it requires
\begin{equation}\label{eq:P-rule}
P\;\ge\;\ln\!\bigl((n_{\max}-1)/\varepsilon\bigr)
\end{equation}
with $n_{\max}=\max_i|\mathcal{F}_i|$. The smallest such $P$ is taken, with a margin of a few units, since the curvature of $s_i$ grows linearly with $P$. For example, $n_{\max}=4$ and $\varepsilon=10^{-2}$ give $P\ge5.7$.

\subsection{Contact formulation}\label{sec:contact}

One body and a rigid foundation may come into contact over a set of $N_n$ candidate nodes. Attention is restricted to small displacements, small-sliding and frictionless contact, such that the kinematics of the interface are linearized once about the undeformed configuration. The normal gap at the $i$-th candidate node is $g_i(\mathbf{u})=(\mathbf{B}\mathbf{u})_i+r_{0,i}$, where the rows of $\mathbf{B}$ hold the contact normals and $r_{0,i}$ is the initial gap. Equilibrium with the Signorini conditions reads:
\begin{equation}\label{eq:signorini}
\begin{split}
&\mathbf{K}\mathbf{u}-\mathbf{F}-\mathbf{B}^{\top}\mathbf{f}=\mathbf{0}, \\
&g_i\ge0,\quad f_i\ge0,\quad f_i\,g_i=0
\end{split}
\end{equation}
with $\mathbf{K}$ the stiffness matrix, $\mathbf{u}$ the nodal displacements, $\mathbf{F}$ the external load vector and $\mathbf{f}$ the nodal contact force magnitudes. The complementarity condition is where the solution map loses differentiability, and its degenerate index $f_i=g_i=0$ is the biactive node (\autoref{sec:intro-sensitivity}).

The nodal switch $s_i$ enters the contact problem through a single expression, the participation-weighted gap
\begin{equation}\label{eq:weighted-gap}
\begin{split}
&g_i(\mathbf{u},\mathbf{s}) = s_i\,(\mathbf{B}\mathbf{u})_i + r_{0,i} + \lambda\,(1-s_i)^{q}, \\
&\lambda>0, \quad q\ge2
\end{split}
\end{equation}
whose last term denotes a retraction. For $s_i=1$ it reduces to the Signorini gap, and for $s_i=0$ the constraint becomes $r_{0,i}+\lambda\ge0$, which holds identically. Strict positivity of \autoref{eq:weighted-gap} bounds the penetration $d_i=-[(\mathbf{B}\mathbf{u})_i+r_{0,i}]$ admitted at a node with $s_i>0$ by
\begin{equation}\label{eq:penetration-bound}
d_i<\frac{(1-s_i)\,r_{0,i}+\lambda(1-s_i)^{q}}{s_i}
\end{equation}

The bound vanishes at $s_i=1$, and grows continuously as participation falls, so the overlap a node may admit is governed by its participation. A node leaves the contact set by having its constraint weakened and its gap opened, so the degrees of freedom, $\mathbf{K}$, $\mathbf{B}$ and the candidate set are fixed throughout the optimization.

The constraint $g_i>0$ is enforced by an interior-point relaxation \citep{fiacco_nonlinear_1968} instead of an active set or a penalty. Interior-point solvers were proposed for frictional contact by \citet{christensen_formulation_1998} and for frictionless contact by \citet{miyamura_combined_2010}, who regard the perturbation introduced by the barrier parameter as an inaccuracy to be removed. Here the relaxed state at a finite barrier parameter is retained deliberately, because it is smooth with respect to the design. The relaxed state is the stationary point of the barrier potential
\begin{equation}\label{eq:barrier-potential}
\begin{split}
&\Pi_\mu(\mathbf{u}) = \tfrac12\,\mathbf{u}^{\top}\mathbf{K}\mathbf{u}-\mathbf{F}^{\top}\mathbf{u}-\mu^{2}\sum_{i=1}^{N_n}\log g_i, \\
&g_i>0, \forall i \in \overline{1,N_n}
\end{split}
\end{equation}
and, since $\partial g_i/\partial\mathbf{u}=s_i\mathbf{B}_i$,
\begin{equation}\label{eq:central-path}
\mathbf{K}\mathbf{u}-\mathbf{F}-\mathbf{B}^{\top}\mathrm{diag}(\mathbf{s})\,\mathbf{f}=\mathbf{0}, \quad f_i\,g_i=\mu^{2}
\end{equation}

The second relation is the central path \citep{forsgren_interior_2002}, where every candidate node carries a strictly positive force and gap and no active set exists. The same participation scales the force it delivers to the structure, $\mathbf{B}_i^{\top}s_if_i$. The tangent operator is the Hessian of $\Pi_\mu$ that Newton's method assembles,
\begin{equation}\label{eq:tangent}
\mathbf{K}_{\mathrm{t}}=\mathbf{K}+\mathbf{B}^{\top}\mathrm{diag}(\mathbf{k}_c)\,\mathbf{B},
\quad
k_{c,i}=\frac{s_i^{2}\mu^{2}}{g_i^{2}}
\end{equation}
which is symmetric and positive semi-definite, and positive definite when no zero-energy mode of $\mathbf{K}$ is invisible to the participating contact rows. \autoref{app:existence} proves that the relaxed state is unique whenever $\mathbf{K}_{\mathrm{t}}$ is positive definite, and that it exists under a load-compatibility condition. Under the same assumptions, \autoref{app:convergence} shows that, as $\mu\to0$, the relaxed state converges to a solution of the Signorini problem \autoref{eq:signorini}, with an error of order $\mu$. The relaxed state solver is verified in \autoref{app:hertz} against the Hertz benchmark \citep[Chapter~4]{Johnson_1985}.

An emptied node therefore transmits no force and contributes no stiffness, while every quantity stays finite because $g_i\to r_{0,i}+\lambda>0$, as listed in \autoref{tab:vanishing-switch-limits}. The rate at which the residual responds to its participation remains finite and non-zero,
\begin{equation}\label{eq:residual-limit}
\frac{\partial\mathbf{R}}{\partial s_i}=-\mathbf{B}_i^{\top}\frac{\partial(s_if_i)}{\partial s_i}
\;\longrightarrow\;
-\mathbf{B}_i^{\top}\frac{\mu^{2}}{r_{0,i}+\lambda}
\end{equation}
with $\mathbf{R}=\mathbf{K}\mathbf{u}-\mathbf{F}-\mathbf{B}^{\top}\mathrm{diag}(\mathbf{s})\mathbf{f}$. 

\begin{table}[ht]
\caption{Limit of the contact quantities as the participation of a node vanishes}\label{tab:vanishing-switch-limits}
\begin{tabular}{@{}lll@{}}
\toprule
Quantity & Expression & Limit as $s_i\to0$ \\
\midrule
nodal force & $f_i=\mu^{2}/g_i$ & $\mu^{2}/(r_{0,i}+\lambda)$ \\
transmitted force & $\mathbf{B}_i^{\top}s_if_i$ & $\mathbf{0}$ \\
tangent contribution & $k_{c,i}=s_i^{2}f_i/g_i$ & $0$ \\
\botrule
\end{tabular}
\end{table}

The retraction exponent $q$ sets the smoothness of the gap at full participation, while the amplitude $\lambda$ sets the retraction of an emptied node. The exponent is bounded from below by two requirements: $\partial g_i/\partial s_i$ must be Lipschitz in $s_i$, which requires $q\ge2$, and the retraction left at a nearly solid node must be a small fraction $\kappa$ of the element size $h$, e.g., $\kappa\approx0.1$,
\begin{equation}\label{eq:q-rule}
q\;\ge\;\max\Big\{2,\ \frac{\ln\!\big(\lambda/(\kappa h\,s_{\mathrm{hi}})\big)}{\ln\!\big(1/(1-s_{\mathrm{hi}})\big)}\Big\}
\end{equation}
where $s_{\mathrm{hi}}$ is the switch value above which a node is considered fully participating (e.g., $0.95$). The amplitude is chosen such that a half-participating node admits an overlap of the order of one element, such that the surface behind a vanishing node can take over the contact,
\begin{equation}\label{eq:lambda-rule}
\lambda\;\gtrsim\;2^{\,q-1}\big(h-\min_i r_{0,i}\big)
\end{equation}

A larger $q$ weakens the retraction in the grey range, so $q$ is kept at its smallest admissible value and $\lambda$ at the lower bound of \autoref{eq:lambda-rule}. For $\kappa=0.1$, $s_{\mathrm{hi}}=0.95$ and $r_{0,i}\ll h$ this gives $q=2$ and $\lambda\approx2h$. \autoref{app:retraction} derives these effects and rules, and \autoref{tab:D-switch-rules} summarizes them together with the rule for $P$.

\begin{table}[ht]
\caption{Selection rules for the switch parameters}\label{tab:D-switch-rules}
\footnotesize
\begin{tabular*}{\columnwidth}{@{\extracolsep{\fill}}ccc@{}}
\toprule
 & Rule & Rescales with \\
\midrule
$P$ & \autoref{eq:P-rule}, smallest with margin & none ($n_{\max}$ only) \\
$q$ & \autoref{eq:q-rule}, $q\ge2$ & none ($\lambda/h$ fixed) \\
$\lambda$ & \autoref{eq:lambda-rule}, $r_{0,i}+\lambda>0$ & $h$ \\
\botrule
\end{tabular*}
\end{table}

\subsection{Optimization problem}\label{sec:optimization}

The design variables $\rhov$ are found by solving
\begin{equation}\label{eq:opt-problem}
\begin{aligned}
\min_{\boldsymbol{\rho}} \quad & J(\mathbf{u}, \mathbf{f}, \rhob) \\
\text{s.t.} \quad
& \rhot=\mathbf{W}\rhov, \; \rhob=H_{\beta}(\rhot), \; \mathbf{K}=\mathbf{K}(\rhob), \\
& \mathbf{s}=\mathbf{s}(\rhob), \\
& \mathbf{R}\bigl(\mathbf{u}, \mathbf{f}, \rhob\bigr)=\mathbf{0}, \\
& c_j(\mathbf{u}, \mathbf{f}, \rhob)\le 0, \quad j\in\overline{1,m}, \\
& 0\le\rho_e\le1, \quad e\in\overline{1,N_e}
\end{aligned}
\end{equation}
where $J$ is the objective function, and $c_j, \; j\in \overline{1,m}$ are the $m$ constraints. Note that the gaps $\mathbf{g}$ may be recovered from the contact forces $\mathbf{f}$.

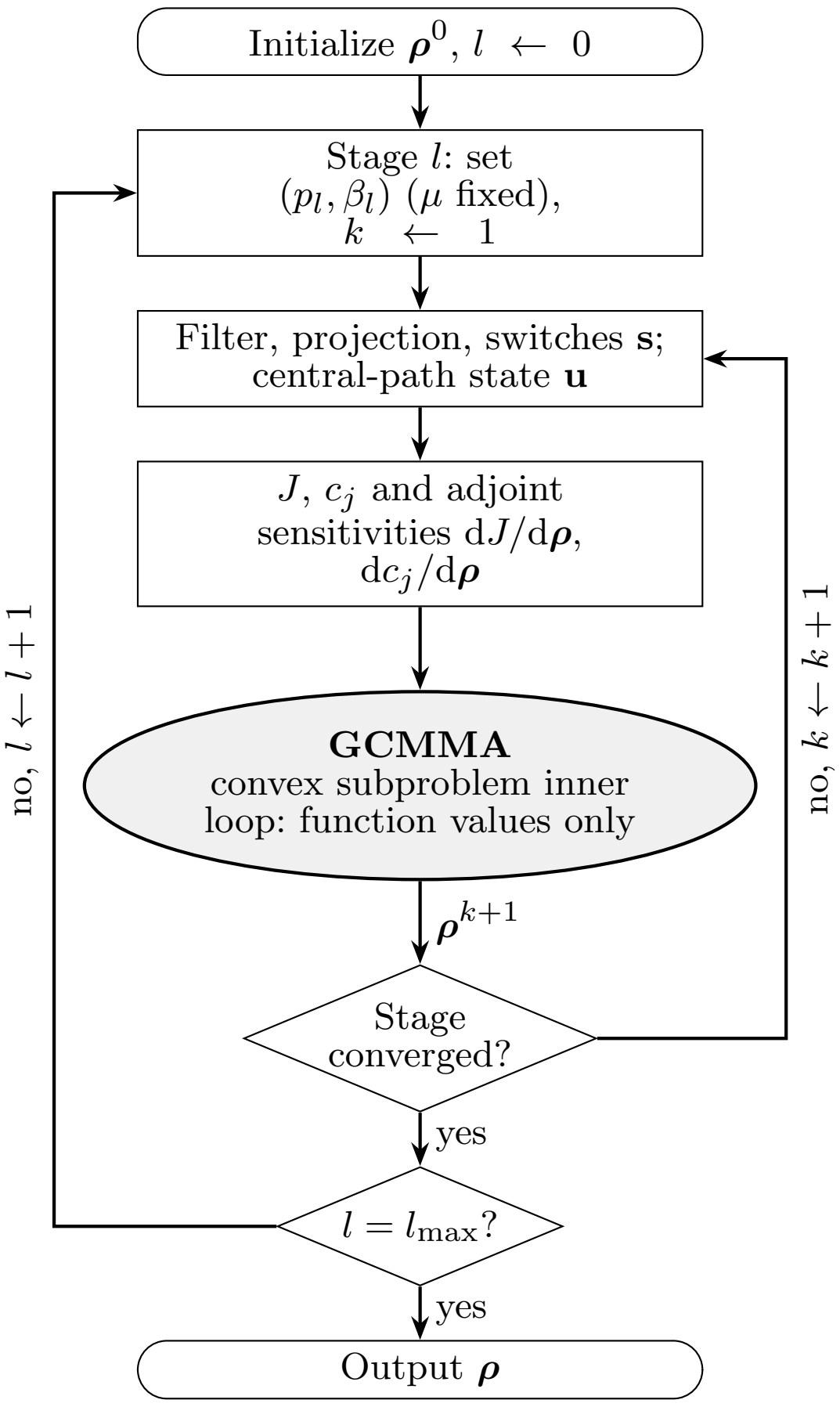
\begin{figure}[t]
\centering
\begin{tikzpicture}[
  node distance=4.5mm,
  box/.style={rectangle,draw,align=center,font=\scriptsize,
              text width=0.60\columnwidth,inner sep=3pt},
  term/.style={box,rounded corners=7pt},
  blob/.style={ellipse,draw,thick,fill=gray!12,align=center,font=\scriptsize,
               text width=0.50\columnwidth,inner sep=3pt},
  dec/.style={diamond,draw,aspect=2.4,align=center,font=\scriptsize,inner sep=0pt},
  arr/.style={-{Stealth[length=2mm]},thick},
  lab/.style={font=\scriptsize,align=left}
]
\node[term] (init) {Initialize $\boldsymbol{\rho}^{0}$, $l\gets0$};
\node[box,below=of init] (stage) {Stage $l$: set\\ $(p_l,\beta_l)$ ($\mu$ fixed),\\ $k\gets1$};
\node[box,below=of stage] (state) {Filter, projection, switches $\mathbf{s}$;\\
   central-path state $\mathbf{u}$};
\node[box,below=of state] (grad) {$J$, $c_j$ and adjoint\\ sensitivities
   $\mathrm{d}J/\mathrm{d}\boldsymbol{\rho}$,\\ $\mathrm{d}c_j/\mathrm{d}\boldsymbol{\rho}$};
\node[blob,below=7mm of grad] (gcmma) {\textbf{GCMMA}\\convex subproblem inner loop: function values only};
\node[dec,below=7mm of gcmma] (conv) {Stage\\converged?};
\node[dec,below=of conv,inner sep=2pt,minimum width=22mm] (last) {$l=l_{\max}$?};
\node[term,below=of last] (end) {Output $\boldsymbol{\rho}$};

\draw[arr] (init) -- (stage);
\draw[arr] (stage) -- (state);
\draw[arr] (state) -- (grad);
\draw[arr] (grad) -- (gcmma);
\draw[arr] (gcmma) -- node[right,lab]{$\boldsymbol{\rho}^{k+1}$} (conv);
\draw[arr] (conv) -- node[right,lab]{yes} (last);
\draw[arr] (last) -- node[right,lab]{yes} (end);

\draw[arr] (conv.east) -| node[pos=0.75,sloped,below,lab]{no, $k\gets k+1$}
      ([xshift=7mm]state.east) -- (state.east);
\draw[arr] (last.west) -| node[pos=0.75,sloped,above,lab]{no, $l\gets l+1$}
      ([xshift=-7mm]stage.west) -- (stage.west);
\end{tikzpicture}
\caption{Optimization workflow. A stage ends when \autoref{eq:stage-stop} holds or after
$N_{\mathrm{it}}$ iterations. GCMMA receives the responses and their gradients at
the current design and returns the next design}
\label{fig:workflow}
\end{figure}

The problem is solved with the globally convergent method of moving asymptotes
(GCMMA) \citep{svanberg_class_2002}, a globally convergent version of MMA \citep{svanberg_method_1987}. The optimization workflow is summarized in \autoref{fig:workflow}, where $p$ and $\beta$ may follow a continuation rule set over the stages $l=0,\dots,l_{\max}$. Note that $\mu=0.05~\sqrt{\mathrm{N\,mm}}$ will be kept fixed to balance accuracy and convergence speed. A stage ends when the relative change of the design variables and the constraint violation are both small,
\begin{equation}\label{eq:stage-stop}
\frac{\|\boldsymbol{\rho}^{k+1}-\boldsymbol{\rho}^{k}\|}{\|\boldsymbol{\rho}^{k}\|}<\varepsilon_{\rho,l}\; \text{and} \; \max_j\, c_j(\boldsymbol{\rho}^{k+1})\le\varepsilon_c 
\end{equation}
or when the iteration count reaches $N_{\mathrm{it}}$. The tolerance $\varepsilon_{\rho,l}$ may be relaxed at the early stages, where the design is still moving between projection levels, and tightened at the last stage.

\subsection{Sensitivity analysis}\label{sec:sensitivity}

Let $\Phi(\mathbf{u},\mathbf{f},\bar{\boldsymbol{\rho}}) \in \{J, c_1, \dots, c_m\}$ denote any differentiable response of \autoref{sec:optimization}. The physical densities $\bar{\boldsymbol{\rho}}$ enter the stiffness and the nodal switches $\mathbf{s}=\mathbf{s}(\bar{\boldsymbol{\rho}})$, which in turn enter through the gap $g_i$ of \autoref{eq:weighted-gap}. The relaxed state of \autoref{sec:contact} is the root of the two residuals
\begin{equation}\label{eq:state-residuals}
\begin{split}
\mathbf{R}_1&=\mathbf{K}(\bar{\boldsymbol{\rho}})\,\mathbf{u}-\mathbf{F}
-\mathbf{B}^{\top}\mathrm{diag}(\mathbf{s}(\bar{\boldsymbol{\rho}}))\,\mathbf{f}=\mathbf{0}, \\
R_{2,i}&=f_i\,g_i(\mathbf{u},s_i(\bar{\boldsymbol{\rho}}))-\mu^{2}=0
\end{split}
\end{equation}

With the multipliers $\mathbf{a}$ for equilibrium and $\boldsymbol{\xi}$ for the relaxed complementarity, the Lagrangian becomes:
\begin{equation}\label{eq:lagrangian}
\mathcal{L}=\Phi+\mathbf{a}^{\top}\mathbf{R}_1+\boldsymbol{\xi}^{\top}\mathbf{R}_2
\end{equation}

Both residuals vanish at the state giving $\mathcal{L}=\Phi$, and the design derivative of $\Phi$ equals the partial derivative of $\mathcal{L}$ at frozen state if $\mathcal{L}$ is stationary with respect to $\mathbf{u}$ and $\mathbf{f}$. Using $\partial g_i/\partial\mathbf{u}=s_i\mathbf{B}_i$, these conditions are
\begin{equation}\label{eq:adjoint-stationarity}
\begin{split}
&\mathbf{K}\mathbf{a}+\mathbf{B}^{\top}\mathrm{diag}(\mathbf{s})\,\mathrm{diag}(\mathbf{f})\,\boldsymbol{\xi}
=-\Bigl(\frac{\partial\Phi}{\partial\mathbf{u}}\Bigr)^{\!\top}, \\
&\xi_i\,g_i-s_i(\mathbf{B}\mathbf{a})_i=-\frac{\partial\Phi}{\partial f_i}
\end{split}
\end{equation}

Substituting $\xi_i=[\,s_i(\mathbf{B}\mathbf{a})_i-\partial\Phi/\partial f_i\,]/g_i$ into the first block gives a single system,
\begin{equation}\label{eq:adjoint-system}
\mathbf{K}_{\mathrm{t}}\,\mathbf{a}
=-\Bigl(\frac{\partial\Phi}{\partial\mathbf{u}}\Bigr)^{\!\top}
+\mathbf{B}^{\top}\mathrm{diag}\Bigl(\frac{s_if_i}{g_i}\Bigr)
\Bigl(\frac{\partial\Phi}{\partial\mathbf{f}}\Bigr)^{\!\top}
\end{equation}
whose matrix is the barrier tangent $\mathbf{K}_{\mathrm{t}}$ of \autoref{eq:tangent}. Because $\mathbf{K}_{\mathrm{t}}$ is the operator of the last Newton iteration, its factorization is reused, and each response costs one back-substitution.

With $\mathbf{a}$ and $\boldsymbol{\xi}$ available, the derivative with respect to the physical density of element $e$ is the partial derivative of $\mathcal{L}$ at frozen state:
\begin{equation}\label{eq:dPhi-drho-bar}
\begin{split}
\frac{\mathrm{d}\Phi}{\mathrm{d}\bar{\rho}_e}
&=\underbrace{\frac{\partial\Phi}{\partial\bar{\rho}_e}}_{\text{explicit}}
+\underbrace{\mathbf{a}^{\top}\frac{\partial\mathbf{K}}{\partial\bar{\rho}_e}\mathbf{u}}_{\text{stiffness}}
+\underbrace{\sum_{i}\Theta_i\,\frac{\partial s_i}{\partial\bar{\rho}_e}}_{\text{interface}}, \\
\text{where} \;&\begin{cases}
\Theta_i=-f_i(\mathbf{B}\mathbf{a})_i
+\xi_i f_i\,\dfrac{\partial g_i}{\partial s_i}, \\[6pt]
\dfrac{\partial g_i}{\partial s_i}=(\mathbf{B}\mathbf{u})_i-q\lambda(1-s_i)^{q-1}
\end{cases}
\end{split}
\end{equation}

The first two terms are those of any density-based formulation with a fixed interface. The third is specific to the present one. $\Theta_i$ is the sensitivity of the relaxed state to the participation of node $i$: the equilibrium multiplier acts on the force the node transmits, and the complementarity multiplier acts on the rate at which participation moves the gap. The same nodal switch $\mathbf{s}$ is used for both contact regions, as these values do not depend on the orientation.

The factor $\partial s_i/\partial\bar{\rho}_e$ follows from \autoref{eq:face-indicator-grad}, \autoref{eq:switch} and \autoref{eq:switch-grad}:
\begin{equation}\label{eq:ds-drho-bar}
\frac{\partial s_i}{\partial\bar{\rho}_e}
=\sum_{f\in\mathcal{F}_i}\omega_f\bigl(1+P(\gamma_f-s_i)\bigr)\,
\frac{\partial\gamma_f}{\partial\bar{\rho}_e}
\end{equation}

Finally, the derivative with respect to the design variables follows from the projection and the filter:
\begin{equation}\label{eq:dPhi-drho}
\frac{\mathrm{d}\Phi}{\mathrm{d}\tilde{\rho}_e}
=H'_{\beta}(\tilde{\rho}_e)\,\frac{\mathrm{d}\Phi}{\mathrm{d}\bar{\rho}_e},
\qquad
\frac{\mathrm{d}\Phi}{\mathrm{d}\boldsymbol{\rho}}
=\mathbf{W}^{\top}\,\frac{\mathrm{d}\Phi}{\mathrm{d}\tilde{\boldsymbol{\rho}}}
\end{equation}

\section{Numerical example: pin-loaded lug}\label{sec:results}

\subsection{Case study and optimization setup}\label{sec:setup}

\begin{figure*}[ht]
\centering
\includegraphics[width=\textwidth]{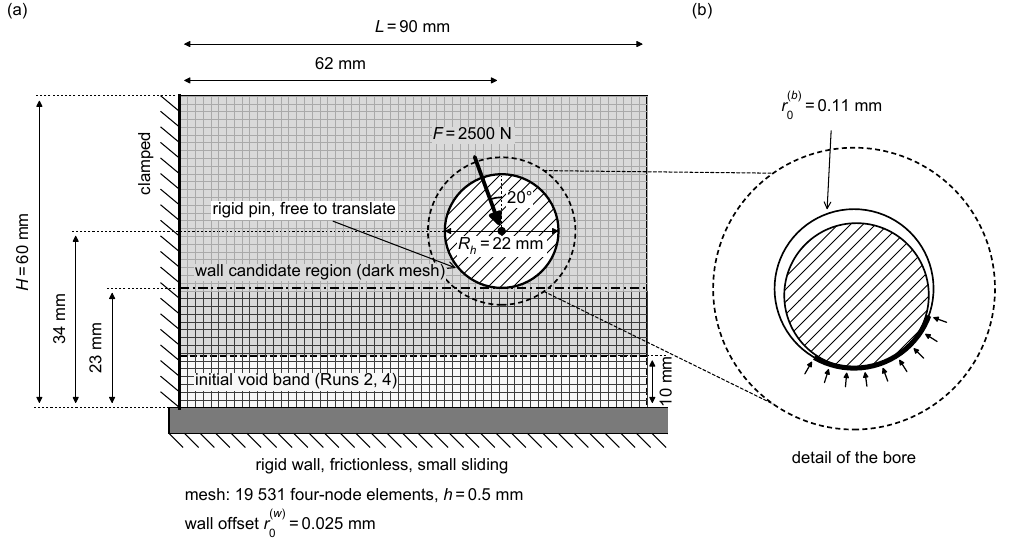}
\caption{(a) Configuration of the lug case study; the dashed band is void at iteration 0 in Runs 2 and 4 only. (b) Bore interface and the arc of bore nodes carrying the pin load, along with a defined initial clearance}\label{fig:lug_schematic}
\end{figure*}

The case study depicted in \autoref{fig:lug_schematic} is a clamped lug with a rigid pin that is free to translate in the plane, such that the load is transmitted only through unilateral contact at the bore. The lug may come into small-sliding, frictionless contact with a rigid wall. Two sets of candidate contact nodes are defined on the fixed mesh. The first comprises the $138$ nodes on the bore, with radial contact normals and initial gaps of $r_0^{(b)}=0.11$~mm. The second comprises the $8165$ wall contact candidate nodes with $0\le y\le23$~mm, i.e., every node between the wall and the bottom of the bore, with the wall normal and initial gaps offset by $0.025$~mm where $x_i=0$~mm such that gaps remain strictly positive. The same nodal switch $\mathbf{s}$ of \autoref{eq:switch} is used for both contact regions in the state problem, since the face indicator $\gamma_f$ of \autoref{eq:face-indicator} depends only on the jump of the densities across a face and not on the orientation of the interface.

Four optimization problems are considered, combining two initial designs and two problem statements, as summarized in \autoref{tab:runs}. The uniform design starts with $\rho_e=V_{\max}$ everywhere, so material is present at the wall from the start. In the void band design, a $10$~mm thick band above the wall is set to $\rho_e=0$, so the wall interface has to form. Runs 1 and 2 minimize the compliance subject to the volume constraint only. Runs 3 and 4 add a minimum clearance $g_{\min}$ under load, equal to the thickness of the void band. The band is introduced such that it provides a feasible starting point for the clearance constraint (Run 4), and that it forces the wall interface to form in the compliance minimization case (Run 2).

\begin{table}[ht]
\caption{Optimization runs}\label{tab:runs}
\begin{tabular}{@{}clll@{}}
\toprule
Run & Initial design & Clearance constraint & Constraints\textsuperscript{a} \\
\midrule
1 & uniform & none & $c_{\mathrm{vol}}$ \\
2 & void band & none & $c_{\mathrm{vol}}$ \\
3 & uniform & $g_{\min}$ & $c_{\mathrm{vol}}$, $c_{g,i}$ \\
4 & void band & $g_{\min}$ & $c_{\mathrm{vol}}$, $c_{g,i}$ \\
\botrule
\end{tabular}
\footnotetext[a]{The length-scale constraints $c^{\mathrm{sol}}_{\mathrm{LS}}$ and $c^{\mathrm{void}}_{\mathrm{LS}}$ of \autoref{eq:ls} are appended to all runs once $M_{\mathrm{nd}}\le M_{\mathrm{nd}}^{\mathrm{LS}}=10\%$}
\end{table}

\subsection{Objective and constraints}\label{sec:opt_prob_case_study}

\subsubsection{Compliance objective}\label{sec:obj_case_study}

The objective is the compliance of the pin written as the work done by the pin load $\mathbf{F}_{\mathrm{p}}$ on the pin displacement $\mathbf{u}_{\mathrm{p}}$ at the relaxed state: 
\begin{equation}\label{eq:J}
C(\mathbf{u})=\mathbf{F}_{\mathrm{p}}^{\top}\mathbf{u}_{\mathrm{p}} .
\end{equation}

\subsubsection{Volume constraint}

The volume constraint acts on the volume fraction of the physical densities, $V=\sum_e V_e\bar\rho_e/\sum_e V_e$, with an upper bound of $V_{\max}=0.35$ in each run:
\begin{equation}\label{eq:cV}
c_{\mathrm{vol}}=\frac{1}{V_{\max}}\,\frac{\sum_e V_e\bar\rho_e}{\sum_e V_e}-1\le0, \; V_{\max} =0.35
\end{equation}

\subsubsection{Minimum clearance constraint}\label{sec:oc-gap}

In Runs 3 and 4 every wall candidate $i$ must keep a clearance to the wall of at least $g_{\min}=10$~mm. The clearance is evaluated at every candidate, not only at the current contact surface, and each node gives its own constraint:
\begin{equation}\label{eq:cg}
\begin{split}
&c_{g,i}=1-\frac{g_{\mathrm{eff},i}}{g_{\min}}\le0, \quad \text{where} \\
&g_{\mathrm{eff},i}=\chi_i\,(\mathbf{B}\mathbf{u})_i+r_{0,i}^{(w)}
+\lambda_g\,(1-\chi_i)^{q}
\end{split}
\end{equation}
with $\lambda_g=12$~mm, larger than the state retraction $\lambda=1.0$~mm, and the same exponent value $q=2$. The material presence $\chi_i\in[0,1]$ switches a node on where there is material and off where
there is none. For $\chi_i=1$ the gap is the true gap, and for $\chi_i\to0$ the retraction $\lambda_g$ lifts it above $g_{\min}$, so a node without material cannot violate the constraint. Geometric constraints on the minimum separation between solid members have been imposed in density-based topology optimization \citep{fernandez_imposing_2020}, but they act on the undeformed design and within the design domain, whereas \autoref{eq:cg} constrains the gap to an opposing body under load.

The presence depends on the densities only. Each element is assigned the dilated density:
\begin{equation}\label{eq:pg-elem}
\begin{split}
\hat\rho_e&=H_{\beta}(\tilde\rho_e;\eta_g), \\
\eta_g&=\eta_{g,0}+(\eta-\eta_{g,0})\frac{\ln(\beta/\beta_0)}{\ln(\beta_{\max}/\beta_0)}
\end{split}
\end{equation}
where $H_\beta(\cdot;\eta_g)$ is \autoref{eq:heaviside} with $\eta$ replaced by a lower threshold starting from $\eta_{g,0}=0.3$, below the starting density. Lowering the threshold yields a dilated design, as in robust formulations \citep{sigmund_manufacturing_2009,wang_projection_2011}. The node then takes the induced-exponential maximum over the set $\mathcal{E}_i$ of elements that touch it:
\begin{equation}\label{eq:pg-node}
\chi_i=\frac{\sum_{e\in\mathcal{E}_i}\hat\rho_e\,e^{P\hat\rho_e}}
{\sum_{e\in\mathcal{E}_i}e^{P\hat\rho_e}},\qquad P=10
\end{equation}

Since $g_{\mathrm{eff},i}$ is not the true gap $g_{\mathrm{true},i}=(\mathbf{B}\mathbf{u})_i+r_{0,i}^{(w)}$ unless $\chi_i=1$, the realized clearance is reported as the minimum of $g_{\mathrm{true},i}$ over the nodes with $\chi_i\ge0.99$. The sharpness $\beta$, the aggregation parameter $P$ and the exponent value $q=2$ are those of the state. The only new parameters are $\eta_g$ and $\lambda_g$. Because \autoref{eq:cg} needs only the densities and the gap $(\mathbf{B}\mathbf{u})_i$, it can be attached to any optimization routine and any contact formulation, with or without a nodal participation switch. All candidate nodes are monitored, but to limit the number of constraints only a working set $\mathcal{W}$ enters the GCMMA subproblem: the nodes with $g_{\mathrm{eff},i}\le\theta_g g_{\min}$, $\theta_g=2$, excluding those with $\chi_i\le\chi_{\mathrm{rank}}=10^{-4}$, and at most the $n_g=500$ of them with the smallest $g_{\mathrm{eff},i}$. The set is re-selected at each accepted iterate and held fixed in the inner loop. For larger problems the KS function of \autoref{eq:ks} may be used instead of separate constraints to aggregate them into one \citep{poon_adaptive_2007}.

\subsubsection{Minimum length scale constraint}\label{sec:lengthscale}

Filtering and projection with an intermediate threshold impose no minimum length scale on either phase \citep{lazarov_length_2016}, so the constraint set is extended with the solid and void length-scale constraints (LS) of \citet{zhou_minimum_2015}, also used by \citet{niu_topology_2019}. These use a weight with constant $a_{\mathrm{LS}}$ and the violations of the erosion and dilation thresholds $\eta_{\mathrm{ero}}$ and $\eta_{\mathrm{dil}}$:
\begin{equation}\label{eq:ls-aux}
\begin{aligned}
w_e&=\exp\!\bigl(-a_{\mathrm{LS}}\lVert\nabla\tilde\rho_e\rVert^{2}\bigr),\\
m^{\mathrm{ero}}_e&=\min\{\tilde\rho_e-\eta_{\mathrm{ero}},0\},\\
m^{\mathrm{dil}}_e&=\min\{\eta_{\mathrm{dil}}-\tilde\rho_e,0\}
\end{aligned}
\end{equation}
and read
\begin{equation}\label{eq:ls}
\begin{aligned}
&c^{\mathrm{sol}}_{\mathrm{LS}}=\frac{1}{N_e}\sum_e\bar\rho_e\,w_e\,
\bigl(m^{\mathrm{ero}}_e\bigr)^{2}-\varepsilon_{\mathrm{LS}}\le0,\\
&c^{\mathrm{void}}_{\mathrm{LS}}=\frac{1}{N_e}\sum_e(1-\bar\rho_e)\,w_e\,
\bigl(m^{\mathrm{dil}}_e\bigr)^{2}-\varepsilon_{\mathrm{LS}}\le0
\end{aligned}
\end{equation}
with the tolerance $\varepsilon_{\mathrm{LS}}$ and all parameter values given in \autoref{sec:parameters}. The constraints are inactive on a design that already satisfies the length scale.

Whether the constraints are meaningful depends on how crisp the design is. This is measured by the measure of non-discreteness of \citet{sigmund_morphology-based_2007}:
\begin{equation}\label{eq:mnd}
M_{\mathrm{nd}}=\frac{1}{N_e}\sum_e 4\bar\rho_e(1-\bar\rho_e)\times100\%,
\end{equation}
which is 0\% for a design with only solid and void elements and 100\% when every element has $\bar\rho_e=0.5$. At low $\beta$ the projected design is mostly grey, $M_{\mathrm{nd}}$ is large, and the weight in \autoref{eq:ls} is evaluated on a field that is not yet a structure. The constraints are therefore appended only once $M_{\mathrm{nd}}\le M_{\mathrm{nd}}^{\mathrm{LS}}=10\%$, at which point the interfaces are narrow enough for a length-scale violation to be well defined. This agrees with the observation of \citet{lazarov_length_2016} that such geometric constraints must be applied to an existing topology. As the number of constraints changes at that iteration, the per-constraint approximation parameters of GCMMA are re-initialized.

\subsection{Continuation scheme}

The SIMP exponent $p$ and the projection sharpness $\beta$ are raised together over stages $l=0,\dots,l_{\max}$:
\begin{equation}\label{eq:continuation}
\begin{split}
&p_l=\min\{p_0+l\,\Delta p,\;p_{\max}\},\\
&\beta_l=\min\{r_\beta^{\,l}\beta_0,\;\beta_{\max}\}
\end{split}
\end{equation}
with the initial values $p_0$ and $\beta_0$, the increment $\Delta p$, the factor $r_\beta$ and the upper bounds $p_{\max}$ and $\beta_{\max}$, while the barrier parameter $\mu$ is kept fixed. At each stage change the design variables $\rhov$ are carried over, the responses and sensitivities are re-evaluated at the new $(p,\beta,\eta_g)$, and the GCMMA asymptotes continue from the previous iterations. A stage ends when at least $N_{\min}$ iterations have been performed in it, the clearance is feasible over all wall candidates, $\max_i c_{g,i}\le\varepsilon_g$ (not needed in Runs 1 and 2), and the compliance has stalled, $|C_k-C_{k-n_{\mathrm s}}|\le\varepsilon_{\mathrm s}|C_k|$ with $C$ counted from the start of the stage, or after $N_{\mathrm{it}}$ iterations. Here the stall of $C$ replaces the design-change test of \autoref{eq:stage-stop}. Requiring clearance feasibility before advancing prevents a sharper projection from freezing an infeasible design. The run terminates when, in the last stage, $\max_j c_j\le\varepsilon_c$, $M_{\mathrm{nd}}\le M_{\mathrm{nd}}^{\mathrm{tol}}$ (\autoref{eq:mnd}) and $\lVert\Delta\boldsymbol{\rho}\rVert_\infty\le\varepsilon_x$, or after $N_{\max}$ iterations in total. The procedure common to all four runs is given in \autoref{alg:runs}.

\subsection{Parameters}\label{sec:parameters}
\autoref{tab:params} lists all parameters of the case study and the rule by which each was chosen.

\begin{table*}[ht!]
\caption{Parameters of the case study}\label{tab:params}
\footnotesize
\begin{tabular*}{\textwidth}{@{\extracolsep{\fill}}llll@{}}
\toprule
Group & Symbol & Value & Meaning or rule \\
\midrule
Geometry & $L\times H$, $R_h$ & $90\times60$, 11~mm & lug dimension, bore radius \\
 & $h$ & 0.5~mm & mesh element size \\
Load & $F$, angle & 2500~N, $20^{\circ}$ & pin load, from the vertical \\
Initial gaps & $r_0^{(b)}$, $r_0^{(w)}$ & 0.11, 0.025~mm offset at the wall & $1\%$ radial clearance, $0.05h$ \\
Filter & $r$ & 1.5~mm & $3h$ \\
Projection & $\eta$ & 0.5 & threshold \\
SIMP & $E_{\mathrm{void}}/E_{\mathrm{solid}}$ & $10^{-9}$ & void stiffness ratio \\
Volume & $V_{\max}$ & 0.35 & volume fraction \\
Switch & $P$ & 10 & aggregation, \autoref{eq:P-rule} \\
State & $\lambda$, $q$ & 1.0~mm, 2 & retraction of the state \\
 & $s_{\min}$ & $10^{-10}$ & nodes left out of the state solve \\
 & $\mu$ & 0.05 $\sqrt{\mathrm{N\,mm}}$ & barrier, fixed, $f_ig_i=\mu^2$ \\
 & Newton tolerance, max.\ iterations & $10^{-10}$, 100 & \\
Clearance & $g_{\min}$ & 10~mm & required clearance \\
 & $\lambda_g$, $q$ & 12~mm, 2 & clearance response retraction \\
 & $\eta_{g,0}$ & $0.3$ & start of the $\eta_g$ ramp, ends at $\eta$ \\
 & $\theta_g$, $n_g$ & 2, $\le500$ & working set: $g_{\mathrm{eff}}\le\theta_g g_{\min}$ \\
 & $\chi_{\mathrm{rank}}$ & $10^{-4}$ & nodes skipped in the ranking \\
Length scale & $\eta_{\mathrm{ero}}$, $\eta_{\mathrm{dil}}$ & 0.6111, 0.3889 & erosion and dilation thresholds \\
 & $a_{\mathrm{LS}}$, $\varepsilon_{\mathrm{LS}}$ & $(r/h)^4=81$, $10^{-5}$ & weight constant, tolerance \\
 & $M_{\mathrm{nd}}^{\mathrm{LS}}$ & 10\% & activation \\
Continuation & $p_0$, $\Delta p$, $p_{\max}$ & 1, 0.25, 3 & SIMP exponent \\
 & $\beta_0$, $r_\beta$, $\beta_{\max}$  & 1, 2, 128 & projection sharpness \\
 & $l_{\max}$ & 8 & number of stages \\
 & $N_{\min}$, $N_{\mathrm{it}}$ & 10, 60 & stage length \\
 & $\varepsilon_g$, $\varepsilon_{\mathrm{s}}$, $n_{\mathrm{s}}$ & $10^{-3}$, $10^{-2}$, 5 & feasibility and stall tests \\
GCMMA & $N_{\mathrm{in}}$ & 15 & max.\ inner iterations \\
Stopping & $\varepsilon_c$, $M_{\mathrm{nd}}^{\mathrm{tol}}$, $\varepsilon_x$ & $10^{-4}$, 1\%, $10^{-3}$ & tolerances \\
 & $N_{\max}$ & 400 & total iterations \\
\botrule
\end{tabular*}
\end{table*}

\begin{algorithm*}[!tp]
\caption{Optimization procedure for Runs 1-4}\label{alg:runs}
\begin{algorithmic}[1]
\Require mesh, candidate sets, parameters of \autoref{tab:params}; initial design $\in\{\text{uniform},\text{void band}\}$; $g_{\min}\in\{\text{none},10~\mathrm{mm}\}$
\Statex \textbf{Stage complete:} $k_l\ge N_{\min}$, $\max_i c_{g,i}\le\varepsilon_g$ and $C$ stalled over $n_{\mathrm s}$ iterations (tolerance $\varepsilon_{\mathrm s}$), or $k_l\ge N_{\mathrm{it}}$
\Statex \textbf{Converged:} $l=l_{\max}$, $\max_j c_j\le\varepsilon_c$, $M_{\mathrm{nd}}\le M_{\mathrm{nd}}^{\mathrm{tol}}$ and $\|\Delta\boldsymbol\rho\|_\infty\le\varepsilon_x$

\Function{Analyse}{$\boldsymbol\rho$}
  \State $\tilde{\boldsymbol\rho}\gets\mathbf{W}\boldsymbol\rho$, $\bar{\boldsymbol\rho}\gets H_\beta(\tilde{\boldsymbol\rho})$, $\mathbf{K}\gets\mathbf{K}(\bar{\boldsymbol\rho})$, $\mathbf{s}\gets\mathbf{s}(\bar{\boldsymbol\rho})$ by \autoref{eq:switch}
  \State solve the central-path state $(\mathbf{u},\mathbf{f})$ by Newton's method (warm start)
  \State $C$, $c_{\mathrm{vol}}$, $M_{\mathrm{nd}}$ by \autoref{eq:J}, \autoref{eq:cV}, \autoref{eq:mnd}
  \If{$g_{\min}$ is set}
    \State $\chi_i,g_{\mathrm{eff},i}$ by \autoref{eq:pg-node} on all wall candidates; select $\mathcal W=\{i:g_{\mathrm{eff},i}\le\theta_g g_{\min},\ \chi_i>\chi_{\mathrm{rank}}\}$ (at most $n_g$, smallest first); $c_{g,i}$ by \autoref{eq:cg}, $i\in\mathcal W$
  \EndIf
  \If{length-scale constraints active} \State $c^{\mathrm{sol}}_{\mathrm{LS}},c^{\mathrm{void}}_{\mathrm{LS}}$ by \autoref{eq:ls} \EndIf
  \State adjoint sensitivities of $C$ and every active $c_j$: one back-substitution with $\mathbf{K}_{\mathrm t}$ each (\autoref{eq:adjoint-system}), then \autoref{eq:dPhi-drho-bar} and the chain rule through $H_\beta$ and $\mathbf{W}$
\EndFunction

\State $\rho_e\gets V_{\max}$ for all $e$; \textbf{if} band \textbf{then} $\rho_e\gets0$ for centroid $y<10$~mm
\State $l,k,k_l\gets0$; $(p,\beta)\gets(1,1)$; $\eta_g\gets\eta_{g,0}$; length-scale constraints inactive
\State \Call{Analyse}{$\boldsymbol\rho$}
\Loop
  \If{Converged \textbf{or} $k=N_{\max}$} \State \textbf{stop} \EndIf
  \State $k\gets k+1$, $k_l\gets k_l+1$
  \If{$l<l_{\max}$ \textbf{and} Stage complete}
    \State $l\gets l+1$, $k_l\gets0$; update $(p,\beta)$ by \autoref{eq:continuation} and $\eta_g$ by \autoref{eq:pg-elem}
  \EndIf
  \If{length-scale constraints inactive \textbf{and} $M_{\mathrm{nd}}\le M_{\mathrm{nd}}^{\mathrm{LS}}$} \State activate $c^{\mathrm{sol}}_{\mathrm{LS}},c^{\mathrm{void}}_{\mathrm{LS}}$ \EndIf
  \If{$(p,\beta)$ or the constraint set changed} \State \Call{Analyse}{$\boldsymbol\rho$} \EndIf
  \State update the GCMMA asymptotes
  \For{$\text{inner}=0,\dots,N_{\mathrm{in}}$}
    \State solve the convex subproblem for $\boldsymbol\rho^{\rm trial}$; evaluate $C$ and all $c_j$ there (function values only, $\mathcal W$ frozen)
    \State \textbf{if} conservative \textbf{then break}; \textbf{else} raise the approximation parameters
  \EndFor
  \State $\boldsymbol\rho\gets\boldsymbol\rho^{\rm trial}$; \Call{Analyse}{$\boldsymbol\rho$}
\EndLoop
\Ensure optimized design $\boldsymbol\rho$
\end{algorithmic}
\end{algorithm*}

\subsection{Optimized designs}\label{sec:designs}

\begin{figure*}[t]
\centering
\includegraphics[width=\textwidth]{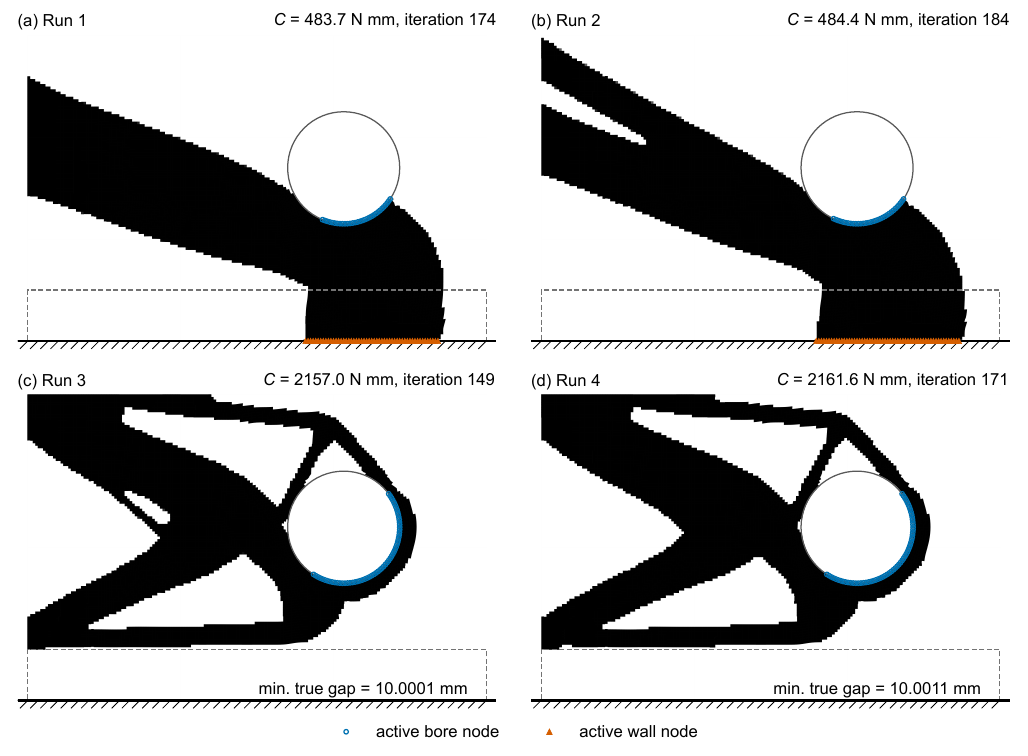}
\caption{Final physical densities $\rhob$ of (a) Run 1, (b) Run 2, (c) Run 3 and (d) Run 4, on a scale from void (white) to solid (black). Top row, compliance only; bottom row, compliance with $g_{\min}=10$~mm; left column, uniform initial design; right column, void band initial design. The dashed rectangle is the band $y<10$~mm, the hatched line the rigid wall and the circle the bore. Open circles mark active bore nodes and triangles active wall nodes}\label{fig:designs}
\end{figure*}

All four runs terminated by the convergence test of \autoref{alg:runs}, after 149 to 184 outer iterations, and none reached the iteration limit $N_{\max}$. \autoref{tab:results} summarizes the final designs. Every run reached the last stage, $p=3$ and $\beta=128$, with $|c_{\mathrm{vol}}|<2\cdot10^{-6}$, $\max_j c_j<0$ and $M_{\mathrm{nd}}\le0.07\%$. The final physical densities $\rhob$ and the active contact nodes are depicted in \autoref{fig:designs}. Since the problem is non-convex, each run returns a local minimum, and the comparisons below hold for these four designs only.

\begin{table*}[t]
\caption{Results of the four runs at the last iteration}\label{tab:results}
\footnotesize
\begin{tabular*}{\textwidth}{@{\extracolsep{\fill}}lcccc@{}}
\toprule
Run & 1 & 2 & 3 & 4 \\
\midrule
Outer iterations & 174 & 184 & 149 & 171 \\
State solves & 539 & 557 & 595 & 683 \\
Mean GCMMA inner iterations & 1.04 & 0.97 & 1.93 & 1.94 \\
Forced stage advances & 0 & 1 & 0 & 0 \\
$C$ [N\,mm] & 483.7 & 484.4 & 2157.0 & 2161.6 \\
$C/C_{\mathrm{Run\,1}}$ & 1 & 1.002 & 4.460 & 4.469 \\
$V$ & 0.35000 & 0.35000 & 0.35000 & 0.35000 \\
$\max_j c_j$ [$10^{-6}$] & $-1.8$ & $-1.7$ & $-0.4$ & $-1.3$ \\
$M_{\mathrm{nd}}$ [\%] & 0.036 & 0.070 & 0.012 & 0.002 \\
Min.\ true gap, $\chi_i\ge0.99$ [mm]& - & - & 10.0001 & 10.0011 \\
Pin $u_{\mathrm{p},x}$ [mm] & 0.100 & 0.103 & 0.167 & 0.163 \\
Pin $u_{\mathrm{p},y}$ [mm] & $-0.169$ & $-0.169$ & $-0.857$ & $-0.861$ \\
Active bore / wall nodes & 31 / 53 & 32 / 57 & 62 / 0 & 62 / 0 \\
Wall contact length [mm] & 26.0 & 28.0 & 0 & 0 \\
Peak bore pressure [MPa] & 286.4 & 283.6 & 388.3 & 382.9 \\
Peak wall pressure [MPa] & 160.3 & 116.0 & - & - \\
\botrule
\end{tabular*}
\end{table*}

\subsubsection{Compliance only}

Runs 1 and 2 converge to the same topology (\autoref{fig:designs}a,b), with compliances of 483.7 and 484.4~N\,mm, i.e., a difference of 0.16\%. In both designs a solid block below the bore rests on the wall between $x\approx54$ and $82$~mm, and a single arm connects the bore to the clamped edge; in Run 2 the arm splits into two branches near the clamp, which may be related to the stage advance that was forced in Run 2 at iteration 60 (\autoref{sec:history}). The contact length on the wall is 26.0~mm in Run 1 and 28.0~mm in Run 2. Since the two final designs differ mainly in the branches near the clamp, the 0.16\% difference in compliance is attributed to different local minima rather than to the formulation.

\begin{figure*}[t]
\centering
\includegraphics[width=\textwidth]{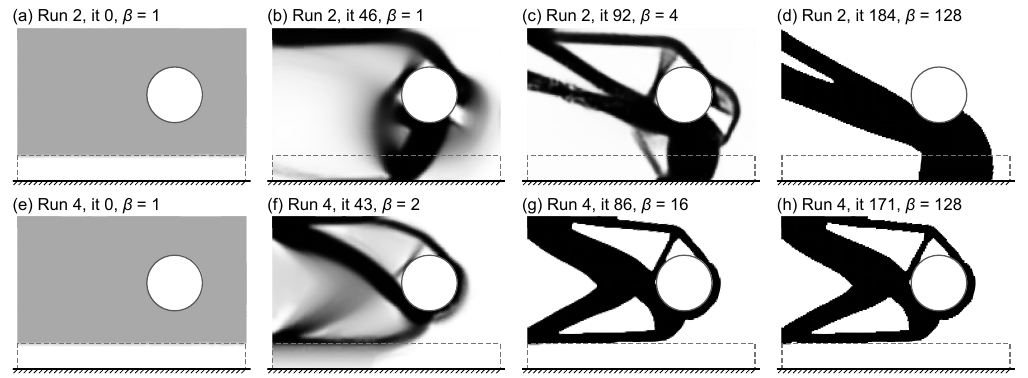}
\caption{Physical densities $\rhob$ of (a)-(d) Run 2 and (e)-(h) Run 4 at iteration 0 and at about 25\%, 50\% and 100\% of the iterations, with the projection sharpness $\beta$ of each iterate. The dashed rectangle is the band that is void in the initial design}\label{fig:snapshots}
\end{figure*}

The wall reactions sum to 2025 and 1964~N, which is 86\% and 84\% of the vertical component of the pin load, 2349~N. The unconstrained designs therefore transfer most of the pin load to the wall, and only the remainder to the clamped edge. Starting from the void band did not prevent this load path: material grows into the band during the first stage (\autoref{fig:snapshots}a-d), and the first active wall node of Run 2 appears at iteration 8, against iteration 7 in Run 1.

\begin{figure*}[t]
\centering
\includegraphics[width=\textwidth]{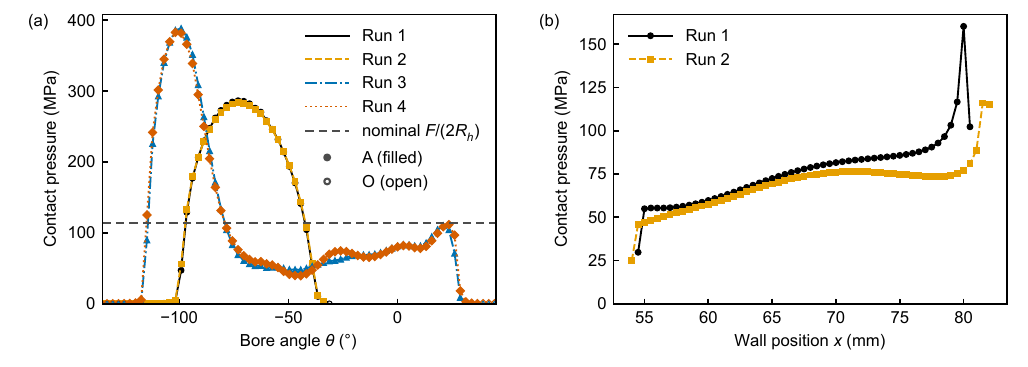}
\caption{Contact pressure of the final designs. (a) Bore pressure against the bore angle $\theta$. Dashed, nominal bearing stress $F/(2R_h)$. (b) Wall pressure against $x$ for the active wall nodes of Runs 1 and 2; Runs 3 and 4 have no wall contact}\label{fig:tractions}
\end{figure*}

The bore tractions of the final designs are shown in \autoref{fig:tractions}a. In Runs 1 and 2 the active bore nodes span $\theta$ from about $-113^{\circ}$ to $-34^{\circ}$, measured about the bore centre with $\theta=-90^{\circ}$ pointing towards the wall. A candidate is counted as active (A) when its contact force exceeds $10^{-3}$ times the largest one, as dropped (X) when $s_i\le s_{\min}$, and as open (O) otherwise. The pressures are nodal forces of the relaxed state divided by tributary areas and are used for reporting only. At $\mu=0.05$ the Hertz benchmark of \autoref{app:hertz} gives a peak pressure 2.3\% below the closed form and an $L^2$ error of 8\%, so the reported peaks are expected to be slightly low.

\subsubsection{Compliance with clearance}

With $g_{\min}=10$~mm the compliance rises to 2157.0~N\,mm in Run 3 and 2161.6~N\,mm in Run 4, i.e., by 346.0\% and 346.2\% relative to the runs without clearance from the same initial design (\autoref{tab:results}). The constraint is active at the optimum: the minimum true clearance over the 2078 wall candidates with $\chi_i\ge0.99$ is 10.0001~mm in Run 3 and 10.0011~mm in Run 4. Both designs keep the band empty, and neither has an active wall node. The pin load is instead carried to the clamped edge by a frame of members around the bore (\autoref{fig:designs}c,d). 

The withdrawal from the wall also changes the bore contact. The number of active bore nodes doubles from 31 to 62, the active arc widens to $-123^{\circ}\le\theta\le37^{\circ}$, and the peak bore pressure changes location (\autoref{fig:tractions}a). A second, lower peak also appears.

Runs 3 and 4 also converge to the same topology, and their compliances differ by 0.21\%. The visible differences are limited to small holes near the clamped edge. Run 3 starts infeasible, with $\min_i g_{\mathrm{eff},i}=4.12$~mm, since the uniform material reaches the wall, and first satisfies $\max_j c_j\le10^{-4}$ at iteration 40, in the second stage ($\beta=2$). Run 4 is feasible at iteration 0 by construction, but the constraint is violated again from iteration 3. As shown in \autoref{fig:snapshots}e-h, intermediate-density material enters the band in both clearance runs: between iterations 5 and 30 it fills 15\% to 19\% of the band volume in Run 4, with physical densities up to 0.84. This material is removed during the stages $\beta=4$ and $8$, and by iteration 100 the band is nearly void in both runs. The manner in which this material satisfies the clearance constraint is examined in \autoref{sec:fields}.

\subsection{Nodal switch and effective gap}\label{sec:fields}

\begin{figure*}[t]
\centering
\includegraphics[width=\textwidth]{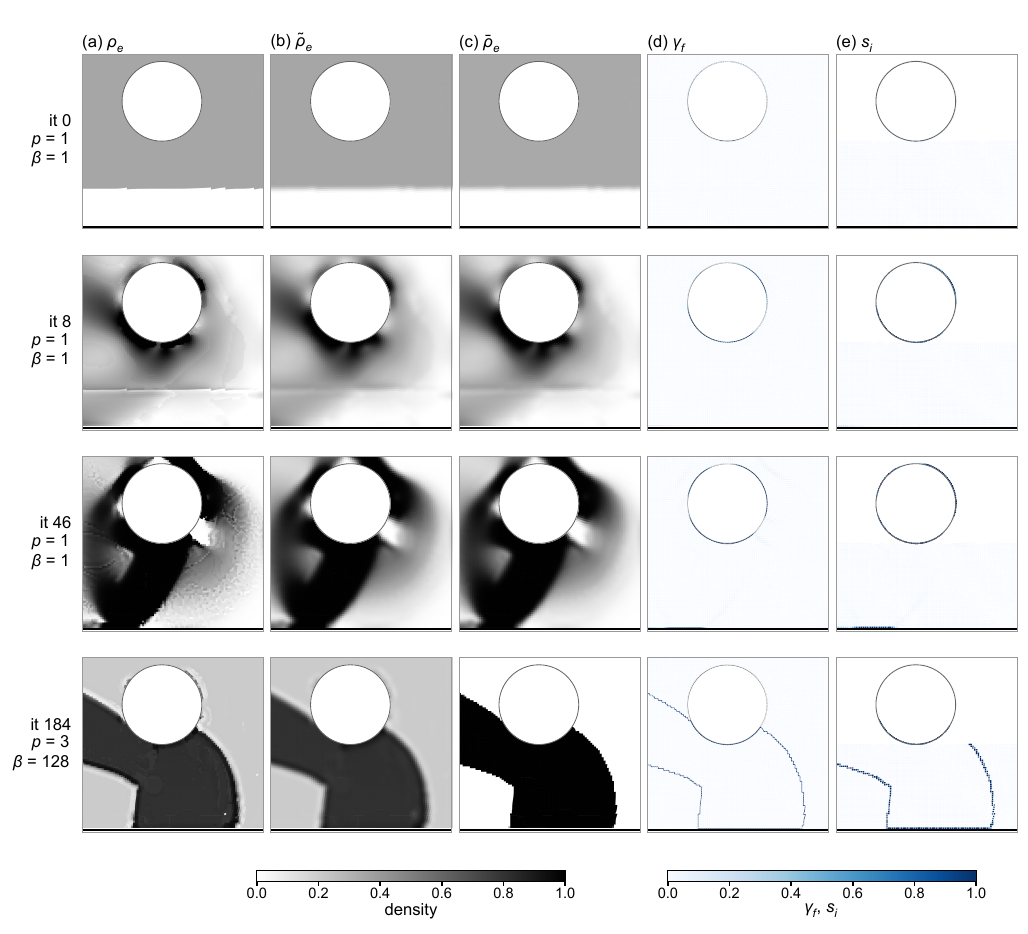}
\caption{Run 2, region of the bore and the wall at iterations 0, 8, 46 and 184 (rows). (a) Design variables $\rho_e$; (b) filtered densities $\tilde\rho_e$; (c) physical densities $\bar\rho_e$; (d) face indicators $\gamma_f$ of \autoref{eq:face-indicator}, drawn on the element edges; (e) nodal switch $s_i$ of \autoref{eq:switch} on the bore and wall candidates. The horizontal line below each panel is the wall}\label{fig:switch}
\end{figure*}

The chain from the design variables to the nodal switch is illustrated for Run 2 in \autoref{fig:switch}, near the bore and the wall. At iteration 0 the design variables are $0.35$ above the band and $0$ in it (\autoref{fig:switch}a), the filter smears the edge of the band over about $r=1.5$~mm (\autoref{fig:switch}b), and at $\beta=1$ the projection changes the densities only slightly (\autoref{fig:switch}c). The face indicators are therefore small everywhere, at most 0.12 on the exterior faces of the bore, and no candidate has $s_i>0.1$ (\autoref{fig:switch}d,e). By iteration 8 the material around the bore has become dense. Material has also reached the wall, mostly to the left of the region shown, where 50 nodes on $y=0$ have $s_i>0.5$. At iteration 46, still at $\beta=1$, a dense column below the bore reaches the wall, and the exterior faces of the domain at $y=0$ under it start to participate. The wall contact then moves towards the bore, from $x\approx46$--$56$~mm at iteration 46 to $x\approx54$--$82$~mm in the final design. Interior nodes of the block, although they are candidates, have $s_i=0$. Note that only the physical densities should be considered for the final design as the design variables are not crisp.

\begin{figure*}[t]
\centering
\includegraphics[width=\textwidth]{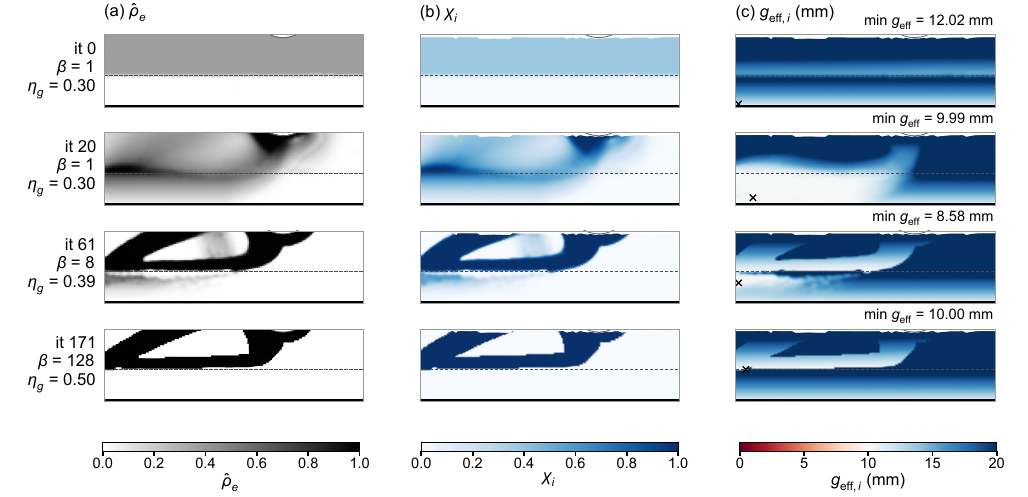}
\caption{Run 4, wall candidate region $0\le y\le23$~mm at iterations 0, 20, 61 and 171 (rows). (a) Dilated densities $\hat\rho_e$ of \autoref{eq:pg-elem}; (b) presence $\chi_i$ of \autoref{eq:pg-node}; (c) effective gap $g_{\mathrm{eff},i}$ of \autoref{eq:cg}, on a diverging scale centred at $g_{\min}=10$~mm and clipped at 20~mm; the cross marks the candidate with the smallest $g_{\mathrm{eff},i}$. The dashed line is $y=g_{\min}$}\label{fig:gap}
\end{figure*}

The clearance response of Run 4 is shown in \autoref{fig:gap} for the wall candidate region $0\le y\le23$~mm. At iteration 0 the band is void, its candidates have $\chi_i=0$ and $g_{\mathrm{eff},i}=r_{0,i}+\lambda_g\ge12.0$~mm, so the constraint is satisfied with the smallest value on the void nodes at the wall. At iteration 20 the band holds intermediate densities (\autoref{fig:gap}a), but at $\beta=1$ and $\eta_g=0.3$ their presence stays below one (\autoref{fig:gap}b), and $g_{\mathrm{eff},i}$ remains close to $g_{\min}$ although this material lies below $y=10$~mm (\autoref{fig:gap}c), since the retraction term $\lambda_g(1-\chi_i)^2$ of \autoref{eq:cg} lifts the effective gaps of the band candidates. At iteration 61, the first iterate at $\beta=8$, the sharper projection raises the presence of the remaining band material. The optimizer then removes the material, and from iteration 80 the band is nearly void. Intermediate densities can therefore lower the clearance demand at small $\beta$, even with the dilated threshold $\eta_g<\eta$, and the clearance of the material is enforced fully only once the design is nearly crisp.

\subsection{Convergence and constraint behaviour}\label{sec:history}

\begin{figure}[t]
\centering
\includegraphics[width=\columnwidth]{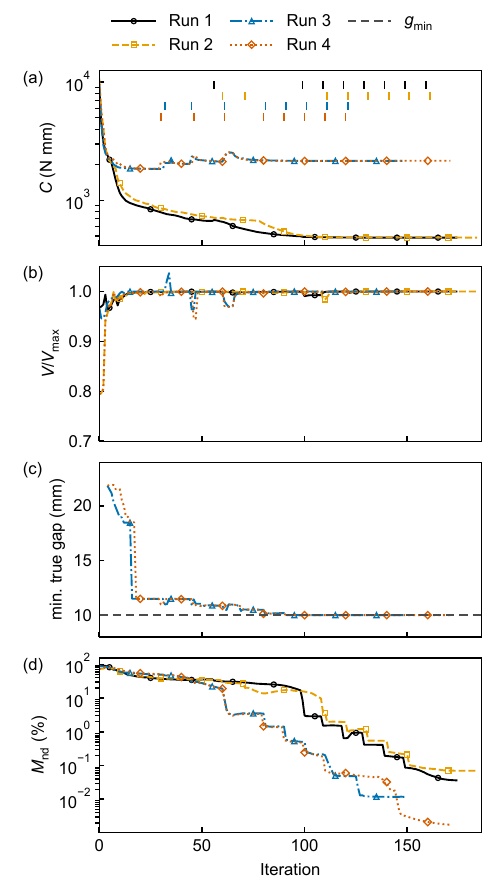}
\caption{Iteration histories of Runs 1-4. (a) Compliance $C$ on a logarithmic scale; the short vertical ticks at the top mark the stage changes of each run, one row per run in the order 1 to 4. (b) Volume relative to $V_{\max}$. (c) Minimum true gap of the wall candidates with $\chi_i\ge0.99$ in Runs 3 and 4; dashed, $g_{\min}$. (d) Measure of non-discreteness}\label{fig:convergence}
\end{figure}

The iteration histories of the four runs are shown in \autoref{fig:convergence}. Each run takes eight stage changes. In Runs 1, 3 and 4 every stage ended through the feasibility and stall test, while in Run 2 the first stage was ended by $N_{\mathrm{it}}$ at iteration 60. In Runs 3 and 4, stage advancement was held back by the feasibility test for 27 and 25 iterations, respectively, and no stage had to be forced.

The compliance changes most at the first stage changes of the clearance runs. To separate the two parameters, the last design of each of these stages was re-evaluated at the new $p$ with the old $\beta$, and at the old $p$ with the new $\beta$. At the first change, the compliance of the unchanged design rises by 13.7\% in Run 3 and 14.4\% in Run 4, of which the increase of $p$ alone accounts for 11.0\% and 11.4\% and that of $\beta$ alone for 2.3\% and 2.5\%. The same evaluation gives 3.2\% and 3.0\% in Runs 1 and 2. At these designs, elements with $0.1<\bar\rho_e<0.9$ make up 61\% and 62\% of the volume in Runs 3 and 4, against 47\% and 42\% in Runs 1 and 2. The jumps are therefore mainly caused by the SIMP penalization of the larger fraction of intermediate densities in the clearance runs, part of which lies in the band (\autoref{sec:fields}), and less by the sharper projection. Away from stage changes, the largest change of $C$ between consecutive iterations in the second half of each run is 0.5\% in Runs 1, 3 and 4 and 1.1\% in Run 2.

The contact interface moves throughout the optimization while the compliance changes continuously. Summed over all iterations, the bore nodes change their state (A, O or X) 338, 380, 162 and 153 times in Runs 1-4. In the last 20 iterations no bore node and at most seven wall candidates change state, while $C$ varies by less than $10^{-5}$ in relative terms.

The length-scale constraints were added at iterations 100, 109, 62 and 62 of Runs 1-4. When they are added, the current design violates them, the volume fraction changes by at most 1.6\%, and the clearance remains within $10^{-3}$ of $g_{\min}$ in relative terms. The compliance rises by 8.0\% and 7.9\% in Runs 3 and 4, where the addition follows the stage change $\beta=4\to8$ by one iteration, but by less than 0.3\% in Runs 1 and 2. Feasibility with respect to all constraints is restored after 9, 2, 3 and 4 iterations, respectively. The runs required 539 to 683 state solves. The trial designs of the GCMMA inner loop, which need function values only and no adjoint, account for 66\% of the state solves in Runs 1 and 2 and 73\% in Runs 3 and 4, where the clearance constraints double the mean number of inner iterations from about one to about two.

\section{Conclusions}\label{sec:conclusion}

The present study introduces a nodal contact participation factor that makes the contact interface in density-based topology optimization a differentiable function of the densities on a fixed mesh, and solves the contact state on the central path of an interior-point relaxation. The method was demonstrated on a pin-loaded lug in frictionless contact with a rigid wall, with and without a minimum clearance of 10~mm and from a uniform and a void band initial design.

The main findings are the following:
\begin{enumerate}
\item \textbf{Interface formation}: without a clearance requirement, the optimizer grew material through an initially void band and formed a wall contact interface, which carries 84\% of the vertical pin load component. The uniform start reached the same topology, with a compliance 0.16\% lower.
\item \textbf{Interface withdrawal}: the clearance requirement removed all material from the wall region. The constraint is active at the optimum, and the compliance increased by 346\%.
\item \textbf{Start dependence}: the infeasible uniform start became feasible at iteration 40, and the feasible void band start passed through infeasible designs with grey material in the band. Both reached the same topology, with compliances within 0.21\%.
\item \textbf{Continuity}: the contact states changed throughout the optimization, while away from the stage changes the compliance changed by at most 1.1\% between consecutive iterations in the second half of each run.
\end{enumerate}

The scope of the study is small displacements, frictionless small-sliding contact with rigid obstacles, and a two-dimensional problem. Furthermore, the four designs are local minima of a non-convex problem, and no mesh refinement, parameter sweep or comparison with another contact topology optimization method has been carried out; these are left for future work. The contact pressures were reported from the relaxed state. Extending the participation factor to finite sliding, where the kinematic transformation matrix would become a function of the displacements, and to design responses defined on the contact pressure would be the natural next steps.

\section*{Data availability}
\todo{repository or statement of availability of the run folders and the script}

\section*{Replication of results}
\todo{code and input files}

\section*{Author contributions}
\todo{author contributions}

\section*{Funding}

This research is conducted within the research and innovation programme Luchtvaart in Transitie, which is co-funded by the Netherlands National Growth Fund. It is part of the `H2Crash' project, and part of The CrashProof Knowledge Centre \citep[CrashProofLab]{CrashProofLab}. 

\section*{Conflicts of interest}

On behalf of all authors, the corresponding authors state that there is no conflict of interest.

\makeatletter
\appendix
\def\section@seccntprefix{Appendix~}
\def\@seccntformat#1{\csname #1@seccntprefix\endcsname\csname the#1\endcsname\hskip.5em}
\makeatother

\section{Selecting the aggregation exponent $P$}\label{app:switch-params}

Let $n_i=|\mathcal F_i|$ be the number of faces incident on candidate node $i$ and $n_{\max}$ its maximum over the candidates. For a node, let $\omega_f$ be the weights of \autoref{eq:switch} and $d_f=\max_j\gamma_j-\gamma_f\ge0$. The denominator of $\omega_f$ contains the dominant term $e^{P\max_j\gamma_j}$, so $\omega_f\le e^{-Pd_f}$.

\subsection{Accuracy}\label{sec:accuracy_for_P}
The difference between $s_i$ and the largest face indicator is:
\begin{equation}\label{eq:D-defect}
\max_{f\in\mathcal F_i}\gamma_f-s_i=\sum_{f\in\mathcal F_i}\omega_f\,d_f
\end{equation}

The dominant face has $d_f=0$ and does not contribute, so at most $n_i-1$ terms remain. Each is bounded using $\omega_f\le e^{-Pd_f}$, which gives $d_f\,e^{-Pd_f}$. This function is decreasing for $d_f\ge1/P$, and for $d_f<1/P$ it is at most $1/(eP)$. Writing $\Delta$ for the smallest non-zero $d_f$, as in \autoref{eq:switch-defect}, each term is at most $\Delta e^{-P\Delta}$ when $\Delta\ge1/P$, and at most $1/(eP)$ otherwise. In a grey state, where $\Delta$ may be arbitrarily small, the error therefore decays as $1/P$. This is acceptable, as the interface is not yet decided in such states.

On a crisp design the indicators are either $0$ or $1$, so $\Delta=1$ and the error is at most $(n_i-1)e^{-P}$. Requiring this to stay below a tolerance $\varepsilon$ for every candidate node gives
\begin{equation}\label{eq:D-P-lower-bound}
P\;\ge\;\ln\!\big((n_{\max}-1)/\varepsilon\big)
\end{equation}

\subsection{Gradient}\label{sec:gradient_P}
From $\sum_f\omega_f(\gamma_f-s_i)=0$, \autoref{eq:switch-grad} gives
\begin{equation}\label{eq:D-ds-sum}
\sum_{f\in\mathcal F_i}\frac{\partial s_i}{\partial\gamma_f}=1 
\end{equation}

An entry is negative only if $Pd_f>1$. With $x=Pd_f$, $\omega_f\le e^{-x}$ and $1+P(\gamma_f-s_i)\ge1-x$, so each negative entry satisfies
\begin{equation}\label{eq:D-negative-grad-bound}
\Big|\min\Big(0,\frac{\partial s_i}{\partial\gamma_f}\Big)\Big|\le\max_{x\ge1}(x-1)e^{-x}=e^{-2}
\end{equation}
and
\begin{equation}\label{eq:D-abs-grad-sum}
\sum_{f\in\mathcal F_i}\Big|\frac{\partial s_i}{\partial\gamma_f}\Big|\;\le\;1+2(n_i-1)e^{-2}
\end{equation}

Therefore the size of the gradient, including its wrong-signed part, does not grow with $P$. A larger $P$ only concentrates it on the dominant face.

\subsection{Curvature}\label{sec:curvature_P}
A larger $P$ makes the switch less smooth, which affects the steps the optimizer can take. To quantify this, the dependence on $P$ is isolated by writing $\mathbf z=P\boldsymbol\gamma$, such that the aggregate of \autoref{eq:switch} becomes $s_i(\boldsymbol\gamma)=\tfrac1P S(P\boldsymbol\gamma)$, where $S(\mathbf z)=\sum_f z_f e^{z_f}/\sum_j e^{z_j}$. Applying the chain rule twice gives
\begin{equation}\label{eq:D-curvature}
\begin{split}
\nabla^2_{\boldsymbol\gamma}s_i(\boldsymbol\gamma)&=P\,\nabla^2S(P\boldsymbol\gamma), \\
\big\|\nabla^2_{\boldsymbol\gamma}s_i\big\|_2\;&\le\;K_{n_i}\,P
\end{split}
\end{equation}
with $K_{n_i}=\sup_{\mathbf z}\|\nabla^2S(\mathbf z)\|_2$, depending only on the number of faces $n_i$. The curvature of the switch therefore grows in proportion to $P$. This matters in a grey region, where two faces have almost the same indicator and the dominant face can switch. There the gradient of $s_i$ changes quickly over a short distance, so the gradient computed at the current design is reliable only for small steps, and the step size that can be trusted shrinks as $P$ increases. Once $P$ satisfies the accuracy bound of \autoref{eq:D-P-lower-bound}, increasing it further improves nothing but makes the optimization harder, so the smallest admissible $P$ is used.

\subsection{Rule for $P$}\label{sec:rule_for_P}
\autoref{eq:D-P-lower-bound} bounds $P$ from below by accuracy, and \autoref{eq:D-curvature} prices each extra unit in curvature. Take the smallest $P$ satisfying \autoref{eq:D-P-lower-bound}, with a margin of a few units; for example $n_{\max}=4$ and $\varepsilon=10^{-2}$ give $P\ge5.7$. $P$ is dimensionless and is not rescaled with the mesh size, but it is re-evaluated when $n_{\max}$ changes. Beyond $P\approx\ln(1/\epsilon_{\mathrm{mach}})\approx36$ the error of a crisp design is below round-off.

\section{Existence and uniqueness of the relaxed state}\label{app:existence}

Let $\mathbf{R}(\mathbf{u})=\mathbf{K}\mathbf{u}-\mathbf{F}-\mathbf{B}^{\top}\mathrm{diag}(\mathbf{s})\,\mathbf{f}$
be the residual of \autoref{eq:central-path}, with $f_i=\mu^{2}/g_i$ and
$\partial g_i/\partial\mathbf{u}=s_i\mathbf{B}_i$. Then
$\partial(s_if_i)/\partial\mathbf{u}=-s_i^{2}\mu^{2}g_i^{-2}\mathbf{B}_i$, so
\begin{equation}\label{eq:A-tangent}
\begin{split}
&\mathbf{K}_{\mathrm{t}}=\frac{\partial\mathbf{R}}{\partial\mathbf{u}}
=\nabla^{2}\Pi_\mu
=\mathbf{K}+\mathbf{B}^{\top}\mathrm{diag}(\mathbf{k}_c)\mathbf{B}, \\
&k_{c,i}=\frac{s_i^{2}\mu^{2}}{g_i^{2}}
\end{split}
\end{equation}
which is \autoref{eq:tangent}. For any $\mathbf{v}$,
\begin{equation}\label{eq:A-quadratic-form}
\mathbf{v}^{\top}\mathbf{K}_{\mathrm{t}}\mathbf{v}
=\mathbf{v}^{\top}\mathbf{K}\mathbf{v}+\sum_i k_{c,i}\,[(\mathbf{B}\mathbf{v})_i]^{2}\;\ge 0
\end{equation}
since $\mathbf{K}\succeq0$ and $k_{c,i}\ge0$, with $k_{c,i}>0$ iff $s_i>0$. Hence $\mathbf{K}_{\mathrm{t}}\succeq0$ unconditionally. It is positive definite iff
\begin{equation}\label{eq:A-kernel-cond}
\ker\mathbf{K}\cap\{\mathbf{v}:s_i(\mathbf{B}\mathbf{v})_i=0\ \ \forall i\}=\{\mathbf{0}\}
\quad(\star)
\end{equation}
that is, no motion is both free of strain energy and completely unrestricted by contact with the opposing surface.

\begin{lemma}\label{lem:existence-uniqueness}
Let $\mathbf{K}\succeq0$, let $\Omega=\{\mathbf{u}:g_i(\mathbf{u})>0\ \forall i\}$ be non-empty, and assume $(\star)$ and
\begin{enumerate}
\item[(ii)] $\mathbf{F}^{\top}\mathbf{v}<0$ for all $\mathbf{v}\neq\mathbf{0}$ with $\mathbf{K}\mathbf{v}=\mathbf{0}$ and $s_i(\mathbf{B}\mathbf{v})_i\ge0\ \forall i$.
\end{enumerate}
Then for every $\mu>0$, $\Pi_\mu$ has exactly one stationary point in $\Omega$, therefore $(\mathbf{u},\mathbf{g},\mathbf{f})$ exists and is unique.
\end{lemma}

\begin{proof}\mbox{}\par

\emph{Uniqueness.} $\Omega$ is open and convex because $g_i$ is a continuous affine function of $\mathbf{u}$. By \autoref{eq:A-quadratic-form} and $(\star)$, $\Pi_\mu$ is strictly convex because $\nabla^{2}\Pi_\mu=\mathbf{K}_{\mathrm{t}}\succ0$. Any stationary point is therefore the unique global minimizer, and $f_i=\mu^{2}/g_i$ is then unique.

\emph{Existence.} The Weierstrass extreme value theorem will be used: a continuous function on a non-empty compact set attains its minimum. Since $\Omega$ is open and unbounded, the proof will be restricted to $S=\{\mathbf{u}\in\Omega:\Pi_\mu(\mathbf{u})\le c\} \subset \Omega$ with $c=\Pi_\mu(\mathbf{u}_0), \mathbf{u}_0\in\Omega$. A minimizer of $\Pi_\mu$ on $S$ is then a global minimizer on $\Omega$, and since $\Omega$ is open it is a stationary point.

\emph{$S$ is closed and convex.} Since $\Pi_\mu$ is continuous on $\Omega$ and $\Pi_\mu\to+\infty$ as $\mathbf{u}\to\partial\Omega$, $S$ has no accumulation points on $\partial\Omega$, and is therefore closed in $\mathbb{R}^n$. It is convex, being a sublevel set of the convex function $\Pi_\mu$.

\emph{$S$ is bounded.} Suppose $S$ is unbounded. A closed unbounded convex set contains a half-line, so there is $\mathbf{v}\neq\mathbf{0}$ with $\mathbf{u}_0+t\mathbf{v}\in S$ for all $t\ge0$. $S \subset \Omega \Rightarrow g_i(\mathbf{u}_0+t\mathbf{v}) > 0 \; \forall t\ge0 \;\forall i$, therefore $s_i(\mathbf{B}\mathbf{v})_i\ge0 \; \forall i $.

Along the half-line, $g_i(\mathbf{u}_0+t\mathbf{v})=g_i(\mathbf{u}_0)+ts_i(\mathbf{B}\mathbf{v})_i$, therefore $\Pi_\mu(\mathbf{u}_0+t\mathbf{v})=\Pi_\mu(\mathbf{u}_0)+t\,(\mathbf{K}\mathbf{u}_0-\mathbf{F})^{\top}\mathbf{v} +\tfrac12 t^{2}\,\mathbf{v}^{\top}\mathbf{K}\mathbf{v}-\mu^{2}\sum_i\log\!\Bigl(1+\frac{ts_i(\mathbf{B}\mathbf{v})_i}{g_i(\mathbf{u}_0)}\Bigr)$. 

Any linear or quadratic growth dominates the logarithmic term. Two cases follow. If $\mathbf{v}^{\top}\mathbf{K}\mathbf{v}>0$, the quadratic term wins. Otherwise $\mathbf{K}\mathbf{v}=\mathbf{0}$ (as $\mathbf{K}\succeq0$), the linear coefficient reduces to $-\mathbf{F}^{\top}\mathbf{v}$, which is positive by (ii), and the linear term wins.

In both cases $\Pi_\mu(\mathbf{u}_0+t\mathbf{v})\to+\infty$, contradicting
$\Pi_\mu\le c$ on $S$. Hence $S$ is bounded, thus compact.
\end{proof}

\section{Convergence of the relaxed state to the Signorini solution}\label{app:convergence}

For a fixed switch vector $\mathbf{s}$, the Signorini problem \autoref{eq:signorini} is the Karush-Kuhn-Tucker (KKT) system of the convex quadratic program:
\begin{equation}\label{eq:B-qp}
\begin{split}
\min_{\mathbf{u}}\quad &q(\mathbf{u})  =\tfrac12\mathbf{u}^{\top}\mathbf{K}\mathbf{u}-\mathbf{F}^{\top}\mathbf{u} \\
\text{s.t.}\quad &g_i(\mathbf{u})\ge0,\; i\in\overline{1,N_n}
\end{split}
\end{equation}
and the relaxed state of \autoref{sec:contact} is the minimizer of $\Pi_\mu=q-\mu^{2}\sum_i\log g_i$ on its central path. Convergence of a log-barrier central path to the solution set of a convex program with a strictly feasible point is classical \citep[Section~11.2.2, p.~564]{boyd_convex_2004}, so only the steps that depend on the present assumptions are given in full. Only (ii) is needed for the limit. Condition $(\star)$ serves to make the relaxed state unique for each $\mu>0$. The non-uniqueness of the Signorini solution for $\mathbf{K}\succeq0$ is handled by stating the results for every solution and every limit point; uniqueness is needed only to conclude convergence of the whole family.

\begin{proposition}\label{prop:convergence}
Under the assumptions of \autoref{lem:existence-uniqueness}, \autoref{eq:B-qp} has a solution, the family $(\mathbf{u}_\mu,\mathbf{g}_\mu,\mathbf{f}_\mu)$ is bounded for $\mu\in(0,1]$, and every limit point as $\mu\to0$ satisfies the Signorini conditions \eqref{eq:signorini}; in particular, the limit of $\mathbf{u}_\mu$ solves \eqref{eq:B-qp}. Moreover, for every solution $\mathbf{u}^{*}$ of \eqref{eq:B-qp},
\begin{equation}\label{eq:B-energy-bound}
(\mathbf{u}_\mu-\mathbf{u}^*)^{\top}\mathbf{K}(\mathbf{u}_\mu-\mathbf{u}^*)\le N_n\mu^{2}
\end{equation}

If, in addition, a solution $\mathbf{u}^{*}$ with multiplier $\mathbf{f}^{*}$ and active set $A=\{i:f^{*}_i>0\}$ satisfies
\begin{equation}\label{eq:B-active-kernel-cond}
\text{(iii)} \quad \ker\mathbf{K}\cap\{\mathbf{v}:s_i(\mathbf{B}\mathbf{v})_i=0\ \ \forall i\in A\}=\{\mathbf{0}\}
\end{equation}
then $\mathbf{u}^{*}$ is the unique solution of \eqref{eq:B-qp} and $\|\mathbf{u}_\mu-\mathbf{u}^{*}\|=O(\mu)$. This holds in particular if $\mathbf{K}\succ0$.
\end{proposition}

\begin{proof}\mbox{}\par

\emph{Existence of a solution.} The argument of \autoref{lem:existence-uniqueness} applies with $\mu=0$. The sublevel set of $q$ through $\mathbf{u}_0\in\Omega$ is closed and convex, and along any half-line in it $q$ tends to $+\infty$ by the same two cases, with no logarithmic term, so $q$ attains its minimum.

\emph{Energy bound.} Let $\mathbf{u}^*$ be a solution and $\mathbf{d}=\mathbf{u}_\mu-\mathbf{u}^*$. Subtracting the equilibrium equations gives $\mathbf{K}\mathbf{d}=\mathbf{B}^{\top}\mathrm{diag}(\mathbf{s})(\mathbf{f}_\mu-\mathbf{f}^*)$, and $g_{\mu,i}-g^*_i=s_i(\mathbf{B}\mathbf{d})_i$, so $\mathbf{d}^{\top}\mathbf{K}\mathbf{d}=\sum_i(g_{\mu,i}-g^*_i)(f_{\mu,i}-f^*_i)$. With $g_{\mu,i}f_{\mu,i}=\mu^{2}$ and $g^*_if^*_i=0$ this becomes \begin{equation}\label{eq:B-energy-identity}
\mathbf{d}^{\top}\mathbf{K}\mathbf{d}+\sum_i g_{\mu,i}f^{*}_i+\sum_i g^{*}_if_{\mu,i}=N_n\mu^{2}
\end{equation}
All three terms are non-negative, which gives \eqref{eq:B-energy-bound}.

\emph{Boundedness.} Testing the equilibrium equation with $\bar{\mathbf{u}}-\mathbf{u}_\mu$, where $\bar{\mathbf{u}}\in\Omega$ and $\gamma=\min_ig_i(\bar{\mathbf{u}})>0$, and using \eqref{eq:B-energy-identity} and the Cauchy-Schwarz inequality for $\mathbf{K}$, gives
\begin{equation}
\begin{split}
\gamma\sum_if_{\mu,i} & \le N_n\mu^{2}+\sum_if^{*}_ig_i(\bar{\mathbf{u}}) \\
&+\sqrt{N_n}\,\mu\,\bigl[(\bar{\mathbf{u}}-\mathbf{u}^{*})^{\top}\mathbf{K}(\bar{\mathbf{u}}-\mathbf{u}^{*})\bigr]^{1/2}
\end{split}
\end{equation}
so the forces are bounded for $\mu\le1$. For the displacements, this is where (ii) enters. Suppose $\mu_k\to0$ and $\|\mathbf{u}_{\mu_k}\|\to\infty$, and pass to a subsequence with $\mathbf{u}_{\mu_k}/\|\mathbf{u}_{\mu_k}\|\to\mathbf{v}$, $\|\mathbf{v}\|=1$. By \eqref{eq:B-energy-bound} the energy of $\mathbf{u}_{\mu_k}-\mathbf{u}^*$ stays bounded, hence $\mathbf{v}^{\top}\mathbf{K}\mathbf{v}=0$ and $\mathbf{K}\mathbf{v}=\mathbf{0}$. Positive gaps give $\zeta_i:=s_i(\mathbf{B}\mathbf{v})_i\ge0$. Multiplying the equilibrium equation by $\mathbf{v}^{\top}$ gives $-\mathbf{F}^{\top}\mathbf{v}=\sum_if_{\mu_k,i}\zeta_i$. Where $\zeta_i>0$ the gap grows without bound, so $f_{\mu_k,i}=\mu_k^{2}/g_{\mu_k,i}\to0$; where $\zeta_i=0$ the term vanishes. The right-hand side therefore tends to $0$, contradicting $-\mathbf{F}^{\top}\mathbf{v}>0$ from (ii).

\emph{Limit points.} Along any $\mu_k\to0$ a subsequence converges to $(\mathbf{u}^{\infty},\mathbf{g}^{\infty},\bar{\mathbf{f}})$ with $\mathbf{g}^{\infty},\bar{\mathbf{f}}\ge0$. The equilibrium equation passes to the limit and $f_{\mu,i}g_{\mu,i}=\mu^{2}\to0$ gives $\bar f_ig^{\infty}_i=0$. These are the Signorini conditions, which are sufficient for optimality in the convex problem \eqref{eq:B-qp}.

\emph{Uniqueness under (iii).} Let $\mathbf{u}_2$ be another solution and $\mathbf{d}=\mathbf{u}_2-\mathbf{u}^{*}$. Both have the same objective value $q^{*}$ and the midpoint is feasible, so $q^{*}\le q\bigl(\tfrac12(\mathbf{u}^{*}+\mathbf{u}_2)\bigr)=q^{*}-\tfrac18\mathbf{d}^{\top}\mathbf{K}\mathbf{d}$, hence $\mathbf{K}\mathbf{d}=\mathbf{0}$. The convex function $q-\sum_if^{*}_ig_i$ is stationary, hence minimal, at $\mathbf{u}^{*}$, and $q(\mathbf{u}_2)=q(\mathbf{u}^{*})$ then forces $g_i(\mathbf{u}_2)=0$ for $i\in A$. Thus  $s_i(\mathbf{B}\mathbf{d})_i=0$ on $A$ and $\mathbf{d}=\mathbf{0}$ by \eqref{eq:B-active-kernel-cond}.

\emph{Rate under (iii).} The second term of \eqref{eq:B-energy-identity} gives $g_{\mu,i}\le N_n\mu^{2}/f^{*}_i$ for $i\in A$, and for $\mathbf{d}=\mathbf{u}_\mu-\mathbf{u}^*$ one has $s_i(\mathbf{B}\mathbf{d})_i=g_{\mu,i}$ there. The function $\mathcal{N}(\mathbf{v})=(\mathbf{v}^{\top}\mathbf{K}\mathbf{v})^{1/2}+\sum_{i\in A}|s_i(\mathbf{B}\mathbf{v})_i|$ vanishes only for $\mathbf{v}=\mathbf{0}$ by \eqref{eq:B-active-kernel-cond}, so it is a norm, equivalent to the Euclidean one with a constant $C$ independent of $\mu$. By \eqref{eq:B-energy-bound},
\[
\|\mathbf{d}\|\le C\,\mathcal{N}(\mathbf{d})\le C\Bigl(\sqrt{N_n}\,\mu+\sum_{i\in A}\frac{N_n\mu^{2}}{f^{*}_i}\Bigr)=O(\mu)
\]
For $\mathbf{K}\succ0$, \eqref{eq:B-active-kernel-cond} holds trivially and \eqref{eq:B-energy-bound} alone gives
$\|\mathbf{u}_\mu-\mathbf{u}^{*}\|^{2}\le N_n\mu^{2}/\lambda_{\min}(\mathbf{K})$.
\end{proof}

\section{Verification of the state solver}\label{app:hertz}

\begin{figure}[ht]
\centering
\includegraphics[width=\columnwidth]{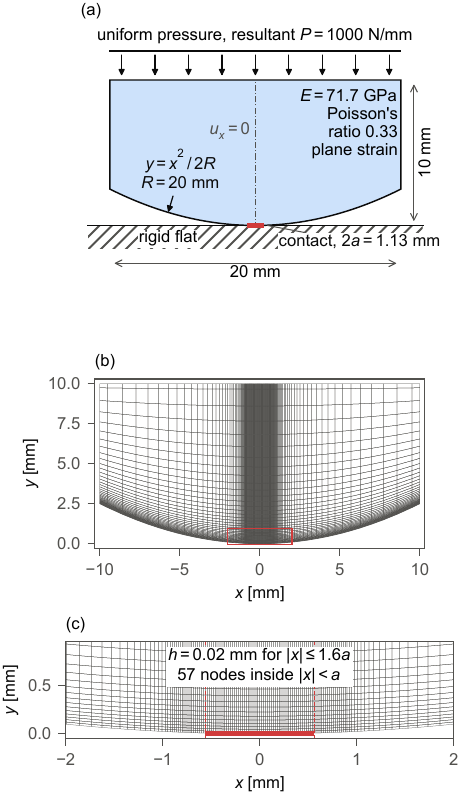}
\caption{Hertz benchmark. (a) Setup; the contact strip width $2a$ is marked by the thick line. (b) Mesh of 5760 bilinear quadrilateral elements with $h=0.02$~mm over $|x|\le1.6a$, growing outwards by a factor of 1.12. (c) Mesh detail at the contact zone}
\label{fig:C-hertz-setup}
\end{figure}

The state solver of \autoref{sec:contact} is verified against the Hertz solution for an elastic cylinder pressed onto a rigid flat foundation by a load $P$ per unit thickness (\autoref{fig:C-hertz-setup}a). For a body of relative curvature $1/R$, the contact region is a strip of width $2a$ with a semi-elliptical pressure distribution \citep[Chapter~4]{Johnson_1985}:
\begin{equation}\label{eq:C-hertz}
\begin{split}
a&=\sqrt{\frac{4PR}{\pi E^{*}}},\\
p(x)&=p_0\sqrt{1-\frac{x^{2}}{a^{2}}}\;\;(|x|<a),\\
p_0&=\frac{2P}{\pi a}=\sqrt{\frac{PE^{*}}{\pi R}}, \quad E^*=\frac{E}{1-\nu^2}
\end{split}
\end{equation}

\begin{figure}[ht]
\centering
\includegraphics[width=\columnwidth]{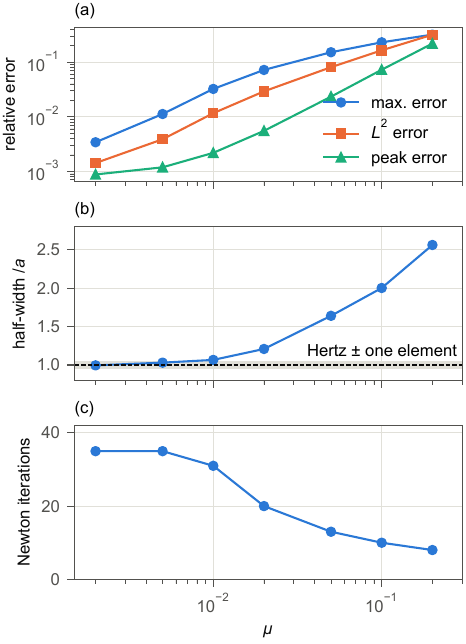}
\caption{Convergence of the Hertz benchmark in $\mu$. (a) Maximum, $L^2$ and peak errors. (b) Half-width of the region where $p>0.01p_0$, relative to $a$; dashed, Hertz. (c) Newton iterations of the state solution from $\mathbf{u}_0=\mathbf{0}$}\label{fig:C-hertz-convergence}
\end{figure}

All lower-face nodes depicted in \autoref{fig:C-hertz-setup}b are candidates with $s_i=1$, so the test isolates the relaxed state from the switch. The initial gaps are $x^{2}/(2R)+10^{-4}$~mm. Every solution starts from $\mathbf{u}_0=\mathbf{0}$, with $\mu\in\{0.2,0.1,0.05,0.02,0.01,0.005,0.002\}$, and Newton iteration stops when the relative equilibrium residual is below $10^{-8}$. Nodal pressures are contact forces divided by tributary lengths of elements incident to each node. Errors are measured over $|x|\le1.5a$: the maximum error is normalized by $p_0$ and the $L^{2}$ error by the $L^{2}$ norm of the Hertz pressure over the same interval (\autoref{tab:C-hertz-error}, \autoref{fig:C-hertz-convergence}a).

The $L^2$ error falls with a local slope of 0.95 to 1.1 down to $\mu=0.02$ and of 1.1 to 1.6 below, reaching 0.14\% at $\mu=0.002$ (\autoref{fig:C-hertz-convergence}a). The maximum error falls more slowly at large $\mu$ (slope 0.5 to 0.8 above $\mu=0.02$) and then steepens to 1.2 to 1.5, reaching 0.34\% at $\mu=0.002$. The peak error falls with a slope of about 1.6 down to $\mu=0.02$, then more slowly, and reaches about 0.1\% for $\mu\le0.005$. The half-width of the region where the pressure exceeds $0.01p_0$ is $2.6a$ at $\mu=0.2$ because the relaxed solution still carries some load outside the contact zone and $1.6a$ at $\mu=0.05$, and it is within one element of the Hertz value for $\mu\le0.005$. Newton iterations rise from 8 at $\mu=0.2$ to 35 at $\mu\le0.005$, and the contact forces sum to the load to a relative $3\cdot10^{-9}$ or better at every $\mu$.

\begin{table}[ht]
\caption{Hertz benchmark: pressure error against the closed form versus $\mu$. The maximum error is relative to $p_0=1131.6$~MPa and the $L^2$ error to the $L^2$ norm of the Hertz pressure, both over $|x|\le1.5a$}\label{tab:C-hertz-error}
\begin{tabular*}{\columnwidth}{@{\extracolsep{\fill}}cccc@{}}
\toprule
$\mu$ & Max. err. & $L^2$ err. & Peak [MPa] \\
\midrule
0.2   & 0.320  & 0.319  & 883.3  \\
0.05  & 0.152  & 0.081  & 1105.2 \\
0.01  & 0.032  & 0.012  & 1129.2 \\
0.002 & 0.0034 & 0.0014 & 1130.6 \\
\botrule
\end{tabular*}
\end{table}

\begin{figure}[t]
\centering
\includegraphics[width=\columnwidth]{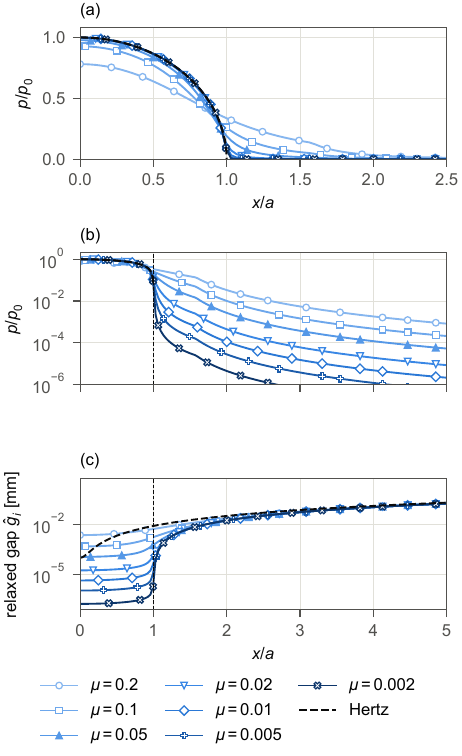}
\caption{Hertz benchmark results for $\mu$ from 0.2 to 0.002. (a) Pressure $p/p_0$ against $x/a$; dashed, Hertz semi-ellipse. (b) The same for $x\ge0$ on a logarithmic scale, showing the pressure floor beyond $x=a$. (c) The relaxed gap against $x/a$}
\label{fig:C-hertz-pressure}
\end{figure}

For $\mu\le0.01$ the computed pressure is indistinguishable from the Hertz semi-ellipse at the scale of \autoref{fig:C-hertz-pressure}a. The relaxation appears in two ways: the peak is low at large $\mu$ (22\% below $p_0$ at $\mu=0.2$), and open nodes carry a small pressure, giving a tail beyond $x=a$ (\autoref{fig:C-hertz-pressure}b). The relaxed gap (\autoref{fig:C-hertz-pressure}c) is smallest at the centre then rises according to $g_i=\mu^2/f_i$, and it is positive at every node by construction.

The choice of $\mu$ balances accuracy against cost. The design problem needs many state solutions, and \autoref{fig:C-hertz-convergence}c shows that lowering $\mu$ from 0.05 to 0.002 raises the Newton iterations per solution from 13 to 35. The responses in the present case study depend on displacements and gaps, whose errors are controlled by \autoref{eq:B-energy-bound}, and not on the pressure distribution. Therefore, $\mu=0.05$ was used.

\section{Retraction exponent $q$ and amplitude $\lambda$}\label{app:retraction}

Let $b_i=(\mathbf B\mathbf u)_i$. From \autoref{eq:weighted-gap}, the gap and its derivatives with respect to the switch are
\begin{equation}\label{eq:D-gap-derivs}
\begin{split}
g_i&=s_ib_i+r_{0,i}+\lambda(1-s_i)^q, \quad q\ge2\\
\frac{\partial g_i}{\partial s_i}&=b_i-q\lambda(1-s_i)^{q-1},\\
\frac{\partial^2 g_i}{\partial s_i^2}&=q(q-1)\lambda(1-s_i)^{q-2}
\end{split}
\end{equation}
The second derivative would be unbounded at $s_i=1$ for $1<q<2$ and bounded for $q\ge2$, so $q\ge2$ is required for $\partial g_i/\partial s_i$ to be Lipschitz in $s_i\in[0,1]$. The case $q=1$ is excluded because the term $\lambda$ would be fully present in the first derivative regardless of $s_i$.

\subsection{Rule for $q$}\label{sec:rule_for_q}
Besides $q\ge2$, the retraction left at a nearly solid node should be a small fraction $\kappa$ of the element size. Requiring $\lambda(1-s_{\mathrm{hi}})^q/s_{\mathrm{hi}}\le\kappa h$ and solving for $q$ gives \autoref{eq:q-rule}. The tolerance is referenced to $h$ and not to the initial gap, because $r_{0,i}$ varies between nodes and vanishes at nodes in initial contact. A larger $q$ weakens the retraction in the grey range, therefore $q$ should be kept at its smallest admissible value.

\subsection{Rule for $\lambda$}\label{sec:rule_for_lambda}
Three conditions apply:
\begin{enumerate}
    \item  $r_{0,i}+\lambda>0$;
    \item a half-participating node should admit an overlap of the order of one element, such that the surface about one element behind a vanishing node can take over the contact. From \autoref{eq:penetration-bound}, $d_{\max}(\tfrac12)=r_{0,i}+\lambda2^{1-q}\gtrsim h$, which gives \autoref{eq:lambda-rule};
     \item the sensitivity of an emptied node to its participation, $\mu^2/(r_{0,i}+\lambda)$ in \autoref{eq:residual-limit}, decreases as $\lambda$ grows, and the signal that void regions send to the optimizer weakens accordingly. No upper bound is imposed; $\lambda$ is taken at the lower bound of \autoref{eq:lambda-rule} such that this signal is as large as the other conditions allow.
\end{enumerate}

\bibliography{sn-bibliography}

\end{document}